%% file: main.tex
\documentclass[11pt]{article}
\usepackage[T1]{fontenc}
\usepackage[utf8]{inputenc}
\usepackage{amsmath,amssymb,amsthm}
\usepackage{newtxtext}
\usepackage[varvw]{newtxmath}

\usepackage[a4paper,margin=25mm,headheight=15pt]{geometry}
\usepackage{graphicx,booktabs,array,tabularx,longtable,microtype}
\usepackage{caption,fancyhdr,xurl,placeins}
\usepackage[hidelinks]{hyperref}
\newcommand{\doi}[1]{\url{https://doi.org/#1}}
\AtBeginEnvironment{thebibliography}{\small\raggedright}
\newcommand{\SR}{\mathrm{SR}}
\newcommand{\BH}{\mathrm{BH}}

\providecommand{\Description}[1]{}
\renewcommand{\arraystretch}{1.16}

\newcommand{\keywords}[1]{\par\smallskip\noindent\textbf{Keywords: }{\def\and{; }#1}}
\hypersetup{pdftitle={Drift Inheritance in Synthetic-Market Backtests: Why Re-scoring and Searching Again Can Differ},pdfsubject={Quantitative finance and backtest evaluation},pdfauthor={Ao Sun and Zhekai Jin}}
\input{generated/fitmean_numbers.tex}
\input{generated/poolbank_numbers.tex}
\input{generated/stage1_numbers.tex}
\input{generated/stage2a_numbers.tex}
\input{generated/stage2b4_numbers.tex}
\input{generated/stage2b_numbers.tex}
\input{generated/stage2c1_numbers.tex}
\input{generated/stage2c2_numbers.tex}
\input{generated/stage3_numbers.tex}
\title{Drift Inheritance in Synthetic-Market Backtests:\\Why Re-scoring and Searching Again Can Differ}
\author{Ao Sun\\[-1pt]{\small\href{mailto:ao.sun@outlook.com}{\texttt{ao.sun@outlook.com}}}
\and Zhekai Jin\\[-1pt]{\small\href{mailto:zhekai.jin24@gmail.com}{\texttt{zhekai.jin24@gmail.com}}}}
\date{}

\begin{document}
\maketitle
\input{sections/core-00.tex}
\input{sections/core-01.tex}
\input{sections/core-02.tex}

\input{sections/core-03.tex}

\input{sections/core-04.tex}

\input{sections/core-05.tex}

\input{sections/core-06.tex}
\input{sections/core-07.tex}

\input{sections/core-08.tex}
\input{sections/core-09.tex}
\FloatBarrier

\input{references.tex}
\clearpage
\appendix
\input{appendix.tex}

\end{document}

%% file: generated/fitmean_numbers.tex
\newcommand{\FitMeanDeltaFitMean}{+0.114}
\newcommand{\FitMeanDeltaFitLo}{+0.060}
\newcommand{\FitMeanDeltaFitHi}{+0.168}
\newcommand{\FitMeanDeltaFitSharePos}{62}
\newcommand{\FitMeanDeltaFitShareBelow}{23}
\newcommand{\FitMeanTotalInstances}{589}
\newcommand{\FitMeanIidPremiumDemeanedMean}{-0.414}
\newcommand{\FitMeanWeakTimingPremiumDemeanedMean}{-0.149}

%% file: generated/poolbank_numbers.tex
\newcommand{\PBTotalInstances}{589}
\newcommand{\PBRMean}{+0.077}
\newcommand{\PBRSd}{0.339}
\newcommand{\PBRMedian}{+0.057}
\newcommand{\PBRLo}{+0.024}
\newcommand{\PBRHi}{+0.130}
\newcommand{\PBRSharePos}{60.5}
\newcommand{\PBIidNullN}{96}
\newcommand{\PBIidNullSameAA}{24}
\newcommand{\PBIidNullSameBB}{21}
\newcommand{\PBIidNullYZeroZeroMean}{-0.062}
\newcommand{\PBIidNullYZeroZeroSd}{0.194}
\newcommand{\PBIidNullYZeroOneMean}{-0.069}
\newcommand{\PBIidNullYZeroOneSd}{0.189}
\newcommand{\PBIidNullYOneZeroMean}{-0.074}
\newcommand{\PBIidNullYOneZeroSd}{0.207}
\newcommand{\PBIidNullYOneOneMean}{-0.096}
\newcommand{\PBIidNullYOneOneSd}{0.228}
\newcommand{\PBIidNullRMean}{-0.027}
\newcommand{\PBIidNullRLo}{-0.071}
\newcommand{\PBIidNullRHi}{+0.017}
\newcommand{\PBIidNullRSd}{0.219}
\newcommand{\PBIidNullDeltaFixedMean}{-0.007}
\newcommand{\PBIidNullDeltaFixedLo}{-0.033}
\newcommand{\PBIidNullDeltaFixedHi}{+0.019}
\newcommand{\PBIidNullDeltaFixedSd}{0.128}
\newcommand{\PBIidNullDeltaFullMean}{-0.034}
\newcommand{\PBIidNullDeltaFullLo}{-0.079}
\newcommand{\PBIidNullDeltaFullHi}{+0.010}
\newcommand{\PBIidNullDeltaFullSd}{0.220}
\newcommand{\PBIidNullCtxMean}{-0.022}
\newcommand{\PBIidNullCtxLo}{-0.047}
\newcommand{\PBIidNullCtxHi}{+0.003}
\newcommand{\PBIidNullCtxSd}{0.124}
\newcommand{\PBIidPremiumN}{239}
\newcommand{\PBIidPremiumSameAA}{77}
\newcommand{\PBIidPremiumSameBB}{72}
\newcommand{\PBIidPremiumTruthInvalidTotal}{5}
\newcommand{\PBIidPremiumYZeroZeroMean}{0.212}
\newcommand{\PBIidPremiumYZeroZeroSd}{0.413}
\newcommand{\PBIidPremiumYZeroOneMean}{0.293}
\newcommand{\PBIidPremiumYZeroOneSd}{0.367}
\newcommand{\PBIidPremiumYOneZeroMean}{0.279}
\newcommand{\PBIidPremiumYOneZeroSd}{0.306}
\newcommand{\PBIidPremiumYOneOneMean}{0.262}
\newcommand{\PBIidPremiumYOneOneSd}{0.310}
\newcommand{\PBIidPremiumRMean}{-0.031}
\newcommand{\PBIidPremiumRLo}{-0.082}
\newcommand{\PBIidPremiumRHi}{+0.019}
\newcommand{\PBIidPremiumRSd}{0.394}
\newcommand{\PBIidPremiumDeltaFixedMean}{+0.081}
\newcommand{\PBIidPremiumDeltaFixedLo}{+0.043}
\newcommand{\PBIidPremiumDeltaFixedHi}{+0.119}
\newcommand{\PBIidPremiumDeltaFixedSd}{0.299}
\newcommand{\PBIidPremiumDeltaFullMean}{+0.049}
\newcommand{\PBIidPremiumDeltaFullLo}{-0.007}
\newcommand{\PBIidPremiumDeltaFullHi}{+0.106}
\newcommand{\PBIidPremiumDeltaFullSd}{0.445}
\newcommand{\PBIidPremiumCtxMean}{-0.017}
\newcommand{\PBIidPremiumCtxLo}{-0.049}
\newcommand{\PBIidPremiumCtxHi}{+0.014}
\newcommand{\PBIidPremiumCtxSd}{0.246}
\newcommand{\PBWeakTimingN}{162}
\newcommand{\PBWeakTimingSameAA}{50}
\newcommand{\PBWeakTimingSameBB}{58}
\newcommand{\PBWeakTimingTruthInvalidTotal}{1}
\newcommand{\PBWeakTimingYZeroZeroMean}{0.852}
\newcommand{\PBWeakTimingYZeroZeroSd}{0.590}
\newcommand{\PBWeakTimingYZeroOneMean}{0.889}
\newcommand{\PBWeakTimingYZeroOneSd}{0.601}
\newcommand{\PBWeakTimingYOneZeroMean}{0.960}
\newcommand{\PBWeakTimingYOneZeroSd}{0.574}
\newcommand{\PBWeakTimingYOneOneMean}{0.966}
\newcommand{\PBWeakTimingYOneOneSd}{0.574}
\newcommand{\PBWeakTimingRMean}{+0.077}
\newcommand{\PBWeakTimingRLo}{+0.024}
\newcommand{\PBWeakTimingRHi}{+0.130}
\newcommand{\PBWeakTimingRSd}{0.339}
\newcommand{\PBWeakTimingDeltaFixedMean}{+0.037}
\newcommand{\PBWeakTimingDeltaFixedLo}{+0.005}
\newcommand{\PBWeakTimingDeltaFixedHi}{+0.069}
\newcommand{\PBWeakTimingDeltaFixedSd}{0.208}
\newcommand{\PBWeakTimingDeltaFullMean}{+0.114}
\newcommand{\PBWeakTimingDeltaFullLo}{+0.060}
\newcommand{\PBWeakTimingDeltaFullHi}{+0.168}
\newcommand{\PBWeakTimingDeltaFullSd}{0.350}
\newcommand{\PBWeakTimingCtxMean}{+0.005}
\newcommand{\PBWeakTimingCtxLo}{-0.024}
\newcommand{\PBWeakTimingCtxHi}{+0.034}
\newcommand{\PBWeakTimingCtxSd}{0.187}
\newcommand{\PBWeakTimingPremiumN}{92}
\newcommand{\PBWeakTimingPremiumSameAA}{37}
\newcommand{\PBWeakTimingPremiumSameBB}{35}
\newcommand{\PBWeakTimingPremiumYZeroZeroMean}{0.916}
\newcommand{\PBWeakTimingPremiumYZeroZeroSd}{0.533}
\newcommand{\PBWeakTimingPremiumYZeroOneMean}{0.951}
\newcommand{\PBWeakTimingPremiumYZeroOneSd}{0.513}
\newcommand{\PBWeakTimingPremiumYOneZeroMean}{0.960}
\newcommand{\PBWeakTimingPremiumYOneZeroSd}{0.494}
\newcommand{\PBWeakTimingPremiumYOneOneMean}{0.950}
\newcommand{\PBWeakTimingPremiumYOneOneSd}{0.481}
\newcommand{\PBWeakTimingPremiumRMean}{-0.001}
\newcommand{\PBWeakTimingPremiumRLo}{-0.068}
\newcommand{\PBWeakTimingPremiumRHi}{+0.066}
\newcommand{\PBWeakTimingPremiumRSd}{0.322}
\newcommand{\PBWeakTimingPremiumDeltaFixedMean}{+0.035}
\newcommand{\PBWeakTimingPremiumDeltaFixedLo}{-0.011}
\newcommand{\PBWeakTimingPremiumDeltaFixedHi}{+0.081}
\newcommand{\PBWeakTimingPremiumDeltaFixedSd}{0.221}
\newcommand{\PBWeakTimingPremiumDeltaFullMean}{+0.034}
\newcommand{\PBWeakTimingPremiumDeltaFullLo}{-0.040}
\newcommand{\PBWeakTimingPremiumDeltaFullHi}{+0.108}
\newcommand{\PBWeakTimingPremiumDeltaFullSd}{0.357}
\newcommand{\PBWeakTimingPremiumCtxMean}{-0.010}
\newcommand{\PBWeakTimingPremiumCtxLo}{-0.049}
\newcommand{\PBWeakTimingPremiumCtxHi}{+0.029}
\newcommand{\PBWeakTimingPremiumCtxSd}{0.187}

%% file: generated/stage1_numbers.tex
\newcommand{\StageOneInstances}{589}
\newcommand{\StageOneMembers}{29}
\newcommand{\StageOneIidNullN}{96}
\newcommand{\StageOneIidPremiumN}{239}
\newcommand{\StageOneWeakTimingN}{162}
\newcommand{\StageOneWeakTimingPremiumN}{92}
\newcommand{\StageOnePrimaryMean}{-0.0238}
\newcommand{\StageOnePrimaryLo}{-0.0780}
\newcommand{\StageOnePrimaryHi}{0.0304}
\newcommand{\StageOnePrimaryP}{0.194}
\newcommand{\StageOnePTwoAIidNullMean}{0.630}
\newcommand{\StageOnePTwoAIidNullLo}{0.560}
\newcommand{\StageOnePTwoAIidNullHi}{0.700}
\newcommand{\StageOnePTwoAIidPremiumMean}{0.542}
\newcommand{\StageOnePTwoAIidPremiumLo}{0.499}
\newcommand{\StageOnePTwoAIidPremiumHi}{0.584}
\newcommand{\StageOnePTwoCIidNullMean}{0.189}
\newcommand{\StageOnePTwoCIidNullLo}{0.149}
\newcommand{\StageOnePTwoCIidNullHi}{0.229}
\newcommand{\StageOnePTwoCIidPremiumMean}{0.220}
\newcommand{\StageOnePTwoCIidPremiumLo}{0.195}
\newcommand{\StageOnePTwoCIidPremiumHi}{0.246}
\newcommand{\StageOnePTwoEIidNullMean}{0.019}
\newcommand{\StageOnePTwoEIidNullLo}{-0.022}
\newcommand{\StageOnePTwoEIidNullHi}{0.060}
\newcommand{\StageOnePTwoFIidPremiumMean}{0.593}
\newcommand{\StageOnePTwoFIidPremiumLo}{0.542}
\newcommand{\StageOnePTwoFIidPremiumHi}{0.643}
\newcommand{\StageOnePThreeAMean}{0.072}
\newcommand{\StageOnePThreeAPHolm}{0.1653}
\newcommand{\StageOnePThreeALo}{0.025}
\newcommand{\StageOnePThreeAHi}{0.119}
\newcommand{\StageOnePThreeBMean}{0.070}
\newcommand{\StageOnePThreeBPHolm}{0.0246}
\newcommand{\StageOnePThreeBLo}{0.009}
\newcommand{\StageOnePThreeBHi}{0.131}
\newcommand{\StageOnePThreeCMean}{0.122}
\newcommand{\StageOnePThreeCPHolm}{0.0004}
\newcommand{\StageOnePThreeCLo}{0.058}
\newcommand{\StageOnePThreeCHi}{0.186}
\newcommand{\StageOnePTwoAIidNullShare}{95.8}
\newcommand{\StageOnePTwoAIidPremiumShare}{95.0}
\newcommand{\StageOnePFourNiTotal}{6}
\newcommand{\StageOnePFourLossTotal}{4}
\newcommand{\StageOnePFiveASlope}{0.412}
\newcommand{\StageOnePFiveASe}{0.017}
\newcommand{\StageOnePFiveBSlope}{0.015}
\newcommand{\StageOnePFiveBSe}{0.016}
\newcommand{\StageOneConfirmed}{18}
\newcommand{\StageOneNotConfirmed}{9}
\newcommand{\StageOneGateClosed}{2}
\newcommand{\StageOneMcsePrimaryRms}{0.0298}
\newcommand{\StageOneMcsePrimarySd}{0.3494}

%% file: generated/stage2a_numbers.tex
\newcommand{\StageTwoAInstances}{525}
\newcommand{\StageTwoAPerWorld}{175}
\newcommand{\StageTwoAUnitsOk}{477}
\newcommand{\StageTwoANotRun}{48}
\newcommand{\StageTwoAAOneIidNullNPlanned}{175}
\newcommand{\StageTwoAAOneIidNullNEstimable}{171}
\newcommand{\StageTwoAAOneIidNullNMissing}{4}
\newcommand{\StageTwoAAOneIidPremiumNPlanned}{175}
\newcommand{\StageTwoAAOneIidPremiumNEstimable}{174}
\newcommand{\StageTwoAAOneIidPremiumNMissing}{1}
\newcommand{\StageTwoAATwoIidNullNPlanned}{175}
\newcommand{\StageTwoAATwoIidNullNEstimable}{169}
\newcommand{\StageTwoAATwoIidNullNMissing}{6}
\newcommand{\StageTwoAATwoIidPremiumNPlanned}{175}
\newcommand{\StageTwoAATwoIidPremiumNEstimable}{170}
\newcommand{\StageTwoAATwoIidPremiumNMissing}{5}
\newcommand{\StageTwoAAThreeWeakTimingNPlanned}{175}
\newcommand{\StageTwoAAThreeWeakTimingNEstimable}{127}
\newcommand{\StageTwoAAThreeWeakTimingNMissing}{48}
\newcommand{\StageTwoAAOneATwoMissingUnits}{14}
\newcommand{\StageTwoAAOneATwoMissingCells}{18}
\newcommand{\StageTwoAAFourIidNullN}{175}
\newcommand{\StageTwoAAFourIidNullMean}{-0.071}
\newcommand{\StageTwoAAFourIidNullLo}{-0.101}
\newcommand{\StageTwoAAFourIidNullHi}{-0.042}
\newcommand{\StageTwoAAFourIidPremiumN}{175}
\newcommand{\StageTwoAAFourIidPremiumMean}{0.333}
\newcommand{\StageTwoAAFourIidPremiumLo}{0.257}
\newcommand{\StageTwoAAFourIidPremiumHi}{0.409}
\newcommand{\StageTwoAAFourWeakTimingN}{127}
\newcommand{\StageTwoAAFourWeakTimingMean}{0.453}
\newcommand{\StageTwoAAFourWeakTimingLo}{0.348}
\newcommand{\StageTwoAAFourWeakTimingHi}{0.559}

%% file: generated/stage2b4_numbers.tex
\newcommand{\StageTwoBFourCorrInstances}{30}
\newcommand{\StageTwoBFourCorrWeakTimingNInstances}{15}
\newcommand{\StageTwoBFourCorrWeakTimingNDefined}{15}
\newcommand{\StageTwoBFourCorrWeakTimingAligned}{329}
\newcommand{\StageTwoBFourCorrWeakTimingMean}{-0.047}
\newcommand{\StageTwoBFourCorrWeakTimingLo}{-0.173}
\newcommand{\StageTwoBFourCorrWeakTimingHi}{0.080}
\newcommand{\StageTwoBFourCorrIidNullNInstances}{15}
\newcommand{\StageTwoBFourCorrIidNullNDefined}{15}
\newcommand{\StageTwoBFourCorrIidNullAligned}{302}
\newcommand{\StageTwoBFourCorrIidNullMean}{0.052}
\newcommand{\StageTwoBFourCorrIidNullLo}{-0.113}
\newcommand{\StageTwoBFourCorrIidNullHi}{0.217}

%% file: generated/stage2b_numbers.tex
\newcommand{\StageTwoBInstances}{30}
\newcommand{\StageTwoBPerWorld}{15}
\newcommand{\StageTwoBCThreePaths}{1,024}
\newcommand{\StageTwoBCThreeLength}{63}
\newcommand{\StageTwoBModel}{azure/anthropic/claude-sonnet-5}
\newcommand{\StageTwoBOneMean}{0.063}
\newcommand{\StageTwoBOneLo}{-0.016}
\newcommand{\StageTwoBOneHi}{0.143}
\newcommand{\StageTwoBOnePHolm}{0.723}
\newcommand{\StageTwoBOneNull}{0.05}
\newcommand{\StageTwoBTwoMean}{-0.002}
\newcommand{\StageTwoBTwoLo}{-0.090}
\newcommand{\StageTwoBTwoHi}{0.086}
\newcommand{\StageTwoBTwoPHolm}{0.887}
\newcommand{\StageTwoBThreeMean}{0.067}
\newcommand{\StageTwoBThreeLo}{-0.007}
\newcommand{\StageTwoBThreeHi}{0.141}
\newcommand{\StageTwoBThreePHolm}{0.214}
\newcommand{\StageTwoBGridIidNullFullSameCOneMean}{0.081}
\newcommand{\StageTwoBGridIidNullFullSameCOneLo}{-0.035}
\newcommand{\StageTwoBGridIidNullFullSameCOneHi}{0.197}
\newcommand{\StageTwoBGridIidNullFullSameCThreeMean}{-0.001}
\newcommand{\StageTwoBGridIidNullFullSameCThreeLo}{-0.031}
\newcommand{\StageTwoBGridIidNullFullSameCThreeHi}{0.028}
\newcommand{\StageTwoBGridIidNullFullNewCOneMean}{-0.235}
\newcommand{\StageTwoBGridIidNullFullNewCOneLo}{-0.421}
\newcommand{\StageTwoBGridIidNullFullNewCOneHi}{-0.049}
\newcommand{\StageTwoBGridIidNullFullNewCThreeMean}{0.020}
\newcommand{\StageTwoBGridIidNullFullNewCThreeLo}{-0.007}
\newcommand{\StageTwoBGridIidNullFullNewCThreeHi}{0.047}
\newcommand{\StageTwoBGridIidNullMechanicalSameCOneMean}{0.144}
\newcommand{\StageTwoBGridIidNullMechanicalSameCOneLo}{-0.023}
\newcommand{\StageTwoBGridIidNullMechanicalSameCOneHi}{0.312}
\newcommand{\StageTwoBGridIidNullMechanicalSameCThreeMean}{0.013}
\newcommand{\StageTwoBGridIidNullMechanicalSameCThreeLo}{-0.028}
\newcommand{\StageTwoBGridIidNullMechanicalSameCThreeHi}{0.054}
\newcommand{\StageTwoBGridIidNullMechanicalNewCOneMean}{-0.082}
\newcommand{\StageTwoBGridIidNullMechanicalNewCOneLo}{-0.285}
\newcommand{\StageTwoBGridIidNullMechanicalNewCOneHi}{0.120}
\newcommand{\StageTwoBGridIidNullMechanicalNewCThreeMean}{-0.006}
\newcommand{\StageTwoBGridIidNullMechanicalNewCThreeLo}{-0.052}
\newcommand{\StageTwoBGridIidNullMechanicalNewCThreeHi}{0.039}
\newcommand{\StageTwoBGridIidNullShuffledSameCOneMean}{0.004}
\newcommand{\StageTwoBGridIidNullShuffledSameCOneLo}{-0.139}
\newcommand{\StageTwoBGridIidNullShuffledSameCOneHi}{0.146}
\newcommand{\StageTwoBGridIidNullShuffledSameCThreeMean}{-0.000}
\newcommand{\StageTwoBGridIidNullShuffledSameCThreeLo}{-0.022}
\newcommand{\StageTwoBGridIidNullShuffledSameCThreeHi}{0.021}
\newcommand{\StageTwoBGridIidNullShuffledNewCOneMean}{0.058}
\newcommand{\StageTwoBGridIidNullShuffledNewCOneLo}{-0.062}
\newcommand{\StageTwoBGridIidNullShuffledNewCOneHi}{0.178}
\newcommand{\StageTwoBGridIidNullShuffledNewCThreeMean}{0.000}
\newcommand{\StageTwoBGridIidNullShuffledNewCThreeLo}{-0.028}
\newcommand{\StageTwoBGridIidNullShuffledNewCThreeHi}{0.028}
\newcommand{\StageTwoBGridIidNullNoNumbersSameCOneMean}{-0.134}
\newcommand{\StageTwoBGridIidNullNoNumbersSameCOneLo}{-0.282}
\newcommand{\StageTwoBGridIidNullNoNumbersSameCOneHi}{0.015}
\newcommand{\StageTwoBGridIidNullNoNumbersSameCThreeMean}{0.033}
\newcommand{\StageTwoBGridIidNullNoNumbersSameCThreeLo}{-0.007}
\newcommand{\StageTwoBGridIidNullNoNumbersSameCThreeHi}{0.074}
\newcommand{\StageTwoBGridIidNullNoNumbersNewCOneMean}{0.030}
\newcommand{\StageTwoBGridIidNullNoNumbersNewCOneLo}{-0.191}
\newcommand{\StageTwoBGridIidNullNoNumbersNewCOneHi}{0.252}
\newcommand{\StageTwoBGridIidNullNoNumbersNewCThreeMean}{0.021}
\newcommand{\StageTwoBGridIidNullNoNumbersNewCThreeLo}{-0.016}
\newcommand{\StageTwoBGridIidNullNoNumbersNewCThreeHi}{0.058}
\newcommand{\StageTwoBGridIidNullFullMinusShuffledSameCOneMean}{0.077}
\newcommand{\StageTwoBGridIidNullFullMinusShuffledSameCOneLo}{-0.109}
\newcommand{\StageTwoBGridIidNullFullMinusShuffledSameCOneHi}{0.264}
\newcommand{\StageTwoBGridIidNullFullMinusShuffledSameCThreeMean}{-0.001}
\newcommand{\StageTwoBGridIidNullFullMinusShuffledSameCThreeLo}{-0.039}
\newcommand{\StageTwoBGridIidNullFullMinusShuffledSameCThreeHi}{0.036}
\newcommand{\StageTwoBGridIidNullFullMinusShuffledNewCOneMean}{-0.293}
\newcommand{\StageTwoBGridIidNullFullMinusShuffledNewCOneLo}{-0.494}
\newcommand{\StageTwoBGridIidNullFullMinusShuffledNewCOneHi}{-0.092}
\newcommand{\StageTwoBGridIidNullFullMinusShuffledNewCThreeMean}{0.020}
\newcommand{\StageTwoBGridIidNullFullMinusShuffledNewCThreeLo}{-0.022}
\newcommand{\StageTwoBGridIidNullFullMinusShuffledNewCThreeHi}{0.061}
\newcommand{\StageTwoBGridIidNullFullMinusNoNumbersSameCOneMean}{0.215}
\newcommand{\StageTwoBGridIidNullFullMinusNoNumbersSameCOneLo}{0.052}
\newcommand{\StageTwoBGridIidNullFullMinusNoNumbersSameCOneHi}{0.378}
\newcommand{\StageTwoBGridIidNullFullMinusNoNumbersSameCThreeMean}{-0.035}
\newcommand{\StageTwoBGridIidNullFullMinusNoNumbersSameCThreeLo}{-0.085}
\newcommand{\StageTwoBGridIidNullFullMinusNoNumbersSameCThreeHi}{0.015}
\newcommand{\StageTwoBGridIidNullFullMinusNoNumbersNewCOneMean}{-0.265}
\newcommand{\StageTwoBGridIidNullFullMinusNoNumbersNewCOneLo}{-0.592}
\newcommand{\StageTwoBGridIidNullFullMinusNoNumbersNewCOneHi}{0.061}
\newcommand{\StageTwoBGridIidNullFullMinusNoNumbersNewCThreeMean}{-0.001}
\newcommand{\StageTwoBGridIidNullFullMinusNoNumbersNewCThreeLo}{-0.047}
\newcommand{\StageTwoBGridIidNullFullMinusNoNumbersNewCThreeHi}{0.046}
\newcommand{\StageTwoBGridIidNullFullMinusMechanicalSameCOneMean}{-0.063}
\newcommand{\StageTwoBGridIidNullFullMinusMechanicalSameCOneLo}{-0.228}
\newcommand{\StageTwoBGridIidNullFullMinusMechanicalSameCOneHi}{0.102}
\newcommand{\StageTwoBGridIidNullFullMinusMechanicalSameCThreeMean}{-0.014}
\newcommand{\StageTwoBGridIidNullFullMinusMechanicalSameCThreeLo}{-0.061}
\newcommand{\StageTwoBGridIidNullFullMinusMechanicalSameCThreeHi}{0.033}
\newcommand{\StageTwoBGridIidNullFullMinusMechanicalNewCOneMean}{-0.152}
\newcommand{\StageTwoBGridIidNullFullMinusMechanicalNewCOneLo}{-0.335}
\newcommand{\StageTwoBGridIidNullFullMinusMechanicalNewCOneHi}{0.030}
\newcommand{\StageTwoBGridIidNullFullMinusMechanicalNewCThreeMean}{0.026}
\newcommand{\StageTwoBGridIidNullFullMinusMechanicalNewCThreeLo}{-0.023}
\newcommand{\StageTwoBGridIidNullFullMinusMechanicalNewCThreeHi}{0.076}
\newcommand{\StageTwoBGridWeakTimingFullSameCOneMean}{0.111}
\newcommand{\StageTwoBGridWeakTimingFullSameCOneLo}{0.031}
\newcommand{\StageTwoBGridWeakTimingFullSameCOneHi}{0.191}
\newcommand{\StageTwoBGridWeakTimingFullSameCThreeMean}{0.063}
\newcommand{\StageTwoBGridWeakTimingFullSameCThreeLo}{-0.016}
\newcommand{\StageTwoBGridWeakTimingFullSameCThreeHi}{0.143}
\newcommand{\StageTwoBGridWeakTimingFullNewCOneMean}{0.001}
\newcommand{\StageTwoBGridWeakTimingFullNewCOneLo}{-0.099}
\newcommand{\StageTwoBGridWeakTimingFullNewCOneHi}{0.101}
\newcommand{\StageTwoBGridWeakTimingFullNewCThreeMean}{-0.002}
\newcommand{\StageTwoBGridWeakTimingFullNewCThreeLo}{-0.090}
\newcommand{\StageTwoBGridWeakTimingFullNewCThreeHi}{0.086}
\newcommand{\StageTwoBGridWeakTimingMechanicalSameCOneMean}{0.037}
\newcommand{\StageTwoBGridWeakTimingMechanicalSameCOneLo}{-0.106}
\newcommand{\StageTwoBGridWeakTimingMechanicalSameCOneHi}{0.181}
\newcommand{\StageTwoBGridWeakTimingMechanicalSameCThreeMean}{-0.004}
\newcommand{\StageTwoBGridWeakTimingMechanicalSameCThreeLo}{-0.045}
\newcommand{\StageTwoBGridWeakTimingMechanicalSameCThreeHi}{0.037}
\newcommand{\StageTwoBGridWeakTimingMechanicalNewCOneMean}{0.033}
\newcommand{\StageTwoBGridWeakTimingMechanicalNewCOneLo}{-0.078}
\newcommand{\StageTwoBGridWeakTimingMechanicalNewCOneHi}{0.145}
\newcommand{\StageTwoBGridWeakTimingMechanicalNewCThreeMean}{0.043}
\newcommand{\StageTwoBGridWeakTimingMechanicalNewCThreeLo}{-0.041}
\newcommand{\StageTwoBGridWeakTimingMechanicalNewCThreeHi}{0.127}
\newcommand{\StageTwoBGridWeakTimingShuffledSameCOneMean}{0.041}
\newcommand{\StageTwoBGridWeakTimingShuffledSameCOneLo}{-0.104}
\newcommand{\StageTwoBGridWeakTimingShuffledSameCOneHi}{0.186}
\newcommand{\StageTwoBGridWeakTimingShuffledSameCThreeMean}{0.008}
\newcommand{\StageTwoBGridWeakTimingShuffledSameCThreeLo}{-0.029}
\newcommand{\StageTwoBGridWeakTimingShuffledSameCThreeHi}{0.046}
\newcommand{\StageTwoBGridWeakTimingShuffledNewCOneMean}{-0.039}
\newcommand{\StageTwoBGridWeakTimingShuffledNewCOneLo}{-0.211}
\newcommand{\StageTwoBGridWeakTimingShuffledNewCOneHi}{0.132}
\newcommand{\StageTwoBGridWeakTimingShuffledNewCThreeMean}{-0.012}
\newcommand{\StageTwoBGridWeakTimingShuffledNewCThreeLo}{-0.049}
\newcommand{\StageTwoBGridWeakTimingShuffledNewCThreeHi}{0.025}
\newcommand{\StageTwoBGridWeakTimingNoNumbersSameCOneMean}{0.159}
\newcommand{\StageTwoBGridWeakTimingNoNumbersSameCOneLo}{-0.043}
\newcommand{\StageTwoBGridWeakTimingNoNumbersSameCOneHi}{0.362}
\newcommand{\StageTwoBGridWeakTimingNoNumbersSameCThreeMean}{-0.013}
\newcommand{\StageTwoBGridWeakTimingNoNumbersSameCThreeLo}{-0.079}
\newcommand{\StageTwoBGridWeakTimingNoNumbersSameCThreeHi}{0.054}
\newcommand{\StageTwoBGridWeakTimingNoNumbersNewCOneMean}{-0.014}
\newcommand{\StageTwoBGridWeakTimingNoNumbersNewCOneLo}{-0.152}
\newcommand{\StageTwoBGridWeakTimingNoNumbersNewCOneHi}{0.125}
\newcommand{\StageTwoBGridWeakTimingNoNumbersNewCThreeMean}{-0.020}
\newcommand{\StageTwoBGridWeakTimingNoNumbersNewCThreeLo}{-0.074}
\newcommand{\StageTwoBGridWeakTimingNoNumbersNewCThreeHi}{0.035}
\newcommand{\StageTwoBGridWeakTimingFullMinusShuffledSameCOneMean}{0.070}
\newcommand{\StageTwoBGridWeakTimingFullMinusShuffledSameCOneLo}{-0.125}
\newcommand{\StageTwoBGridWeakTimingFullMinusShuffledSameCOneHi}{0.266}
\newcommand{\StageTwoBGridWeakTimingFullMinusShuffledSameCThreeMean}{0.055}
\newcommand{\StageTwoBGridWeakTimingFullMinusShuffledSameCThreeLo}{-0.033}
\newcommand{\StageTwoBGridWeakTimingFullMinusShuffledSameCThreeHi}{0.143}
\newcommand{\StageTwoBGridWeakTimingFullMinusShuffledNewCOneMean}{0.040}
\newcommand{\StageTwoBGridWeakTimingFullMinusShuffledNewCOneLo}{-0.141}
\newcommand{\StageTwoBGridWeakTimingFullMinusShuffledNewCOneHi}{0.221}
\newcommand{\StageTwoBGridWeakTimingFullMinusShuffledNewCThreeMean}{0.010}
\newcommand{\StageTwoBGridWeakTimingFullMinusShuffledNewCThreeLo}{-0.069}
\newcommand{\StageTwoBGridWeakTimingFullMinusShuffledNewCThreeHi}{0.089}
\newcommand{\StageTwoBGridWeakTimingFullMinusNoNumbersSameCOneMean}{-0.048}
\newcommand{\StageTwoBGridWeakTimingFullMinusNoNumbersSameCOneLo}{-0.278}
\newcommand{\StageTwoBGridWeakTimingFullMinusNoNumbersSameCOneHi}{0.181}
\newcommand{\StageTwoBGridWeakTimingFullMinusNoNumbersSameCThreeMean}{0.076}
\newcommand{\StageTwoBGridWeakTimingFullMinusNoNumbersSameCThreeLo}{-0.060}
\newcommand{\StageTwoBGridWeakTimingFullMinusNoNumbersSameCThreeHi}{0.212}
\newcommand{\StageTwoBGridWeakTimingFullMinusNoNumbersNewCOneMean}{0.014}
\newcommand{\StageTwoBGridWeakTimingFullMinusNoNumbersNewCOneLo}{-0.161}
\newcommand{\StageTwoBGridWeakTimingFullMinusNoNumbersNewCOneHi}{0.189}
\newcommand{\StageTwoBGridWeakTimingFullMinusNoNumbersNewCThreeMean}{0.018}
\newcommand{\StageTwoBGridWeakTimingFullMinusNoNumbersNewCThreeLo}{-0.076}
\newcommand{\StageTwoBGridWeakTimingFullMinusNoNumbersNewCThreeHi}{0.112}
\newcommand{\StageTwoBGridWeakTimingFullMinusMechanicalSameCOneMean}{0.074}
\newcommand{\StageTwoBGridWeakTimingFullMinusMechanicalSameCOneLo}{-0.123}
\newcommand{\StageTwoBGridWeakTimingFullMinusMechanicalSameCOneHi}{0.270}
\newcommand{\StageTwoBGridWeakTimingFullMinusMechanicalSameCThreeMean}{0.067}
\newcommand{\StageTwoBGridWeakTimingFullMinusMechanicalSameCThreeLo}{-0.007}
\newcommand{\StageTwoBGridWeakTimingFullMinusMechanicalSameCThreeHi}{0.141}
\newcommand{\StageTwoBGridWeakTimingFullMinusMechanicalNewCOneMean}{-0.032}
\newcommand{\StageTwoBGridWeakTimingFullMinusMechanicalNewCOneLo}{-0.142}
\newcommand{\StageTwoBGridWeakTimingFullMinusMechanicalNewCOneHi}{0.077}
\newcommand{\StageTwoBGridWeakTimingFullMinusMechanicalNewCThreeMean}{-0.045}
\newcommand{\StageTwoBGridWeakTimingFullMinusMechanicalNewCThreeLo}{-0.117}
\newcommand{\StageTwoBGridWeakTimingFullMinusMechanicalNewCThreeHi}{0.027}

%% file: generated/stage2c1_numbers.tex
\newcommand{\StageTwoCOneInstances}{128}
\newcommand{\StageTwoCOnePerWorld}{64}
\newcommand{\StageTwoCOneCells}{768}
\newcommand{\StageTwoCOneRIidNullSixtyThreeRatio}{1.141}
\newcommand{\StageTwoCOneRIidNullSixtyThreeLo}{0.877}
\newcommand{\StageTwoCOneRIidNullSixtyThreeHi}{1.607}
\newcommand{\StageTwoCOneRIidNullSixtyThreePHolm}{1.000}
\newcommand{\StageTwoCOneRIidNullSevenFiftySixRatio}{1.267}
\newcommand{\StageTwoCOneRIidNullSevenFiftySixLo}{0.940}
\newcommand{\StageTwoCOneRIidNullSevenFiftySixHi}{1.883}
\newcommand{\StageTwoCOneRIidNullSevenFiftySixPHolm}{1.000}
\newcommand{\StageTwoCOneTIidNullSixtyThreeMean}{0.262}
\newcommand{\StageTwoCOneTIidNullSixtyThreeLo}{-0.213}
\newcommand{\StageTwoCOneTIidNullSixtyThreeHi}{0.737}
\newcommand{\StageTwoCOneTIidNullSixtyThreePHolm}{1.000}
\newcommand{\StageTwoCOneTIidNullTwoFiftyTwoMean}{-0.220}
\newcommand{\StageTwoCOneTIidNullTwoFiftyTwoLo}{-0.450}
\newcommand{\StageTwoCOneTIidNullTwoFiftyTwoHi}{0.010}
\newcommand{\StageTwoCOneTIidNullTwoFiftyTwoPHolm}{1.000}
\newcommand{\StageTwoCOneTIidNullSevenFiftySixMean}{-0.322}
\newcommand{\StageTwoCOneTIidNullSevenFiftySixLo}{-0.471}
\newcommand{\StageTwoCOneTIidNullSevenFiftySixHi}{-0.174}
\newcommand{\StageTwoCOneTIidNullSevenFiftySixPHolm}{1.000}
\newcommand{\StageTwoCOneRWeakTimingSixtyThreeRatio}{0.961}
\newcommand{\StageTwoCOneRWeakTimingSixtyThreeLo}{0.702}
\newcommand{\StageTwoCOneRWeakTimingSixtyThreeHi}{1.293}
\newcommand{\StageTwoCOneRWeakTimingSixtyThreePHolm}{0.723}
\newcommand{\StageTwoCOneRWeakTimingSevenFiftySixRatio}{0.921}
\newcommand{\StageTwoCOneRWeakTimingSevenFiftySixLo}{0.634}
\newcommand{\StageTwoCOneRWeakTimingSevenFiftySixHi}{1.340}
\newcommand{\StageTwoCOneRWeakTimingSevenFiftySixPHolm}{1.000}
\newcommand{\StageTwoCOneTWeakTimingSixtyThreeMean}{-0.703}
\newcommand{\StageTwoCOneTWeakTimingSixtyThreeLo}{-1.428}
\newcommand{\StageTwoCOneTWeakTimingSixtyThreeHi}{0.022}
\newcommand{\StageTwoCOneTWeakTimingSixtyThreePHolm}{1.000}
\newcommand{\StageTwoCOneTWeakTimingTwoFiftyTwoMean}{-0.120}
\newcommand{\StageTwoCOneTWeakTimingTwoFiftyTwoLo}{-0.441}
\newcommand{\StageTwoCOneTWeakTimingTwoFiftyTwoHi}{0.202}
\newcommand{\StageTwoCOneTWeakTimingTwoFiftyTwoPHolm}{1.000}
\newcommand{\StageTwoCOneTWeakTimingSevenFiftySixMean}{-0.084}
\newcommand{\StageTwoCOneTWeakTimingSevenFiftySixLo}{-0.252}
\newcommand{\StageTwoCOneTWeakTimingSevenFiftySixHi}{0.084}
\newcommand{\StageTwoCOneTWeakTimingSevenFiftySixPHolm}{1.000}

%% file: generated/stage2c2_numbers.tex
\newcommand{\StageTwoCTwoInstances}{128}
\newcommand{\StageTwoCTwoPerLaw}{32}
\newcommand{\StageTwoCTwoValidTotal}{124}
\newcommand{\StageTwoCTwoNaTotal}{4}
\newcommand{\StageTwoCTwoVolNullNValid}{30}
\newcommand{\StageTwoCTwoVolNullNNa}{2}
\newcommand{\StageTwoCTwoVolNullMeanD}{0.013}
\newcommand{\StageTwoCTwoVolNullLo}{-0.064}
\newcommand{\StageTwoCTwoVolNullHi}{0.090}
\newcommand{\StageTwoCTwoReversalNValid}{32}
\newcommand{\StageTwoCTwoReversalNNa}{0}
\newcommand{\StageTwoCTwoReversalMeanD}{-0.109}
\newcommand{\StageTwoCTwoReversalLo}{-0.214}
\newcommand{\StageTwoCTwoReversalHi}{-0.003}
\newcommand{\StageTwoCTwoNonlinearNValid}{31}
\newcommand{\StageTwoCTwoNonlinearNNa}{1}
\newcommand{\StageTwoCTwoNonlinearMeanD}{-0.020}
\newcommand{\StageTwoCTwoNonlinearLo}{-0.084}
\newcommand{\StageTwoCTwoNonlinearHi}{0.043}
\newcommand{\StageTwoCTwoBreakNValid}{31}
\newcommand{\StageTwoCTwoBreakNNa}{1}
\newcommand{\StageTwoCTwoBreakMeanD}{-0.005}
\newcommand{\StageTwoCTwoBreakLo}{-0.104}
\newcommand{\StageTwoCTwoBreakHi}{0.095}

%% file: generated/stage3_numbers.tex
\newcommand{\StageThreeCells}{552}
\newcommand{\StageThreeQuarters}{46}
\newcommand{\StageThreeDays}{2,894}
\newcommand{\StageThreeReplications}{2,000}
\newcommand{\StageThreePrimaryPoint}{-0.148}
\newcommand{\StageThreePrimaryLoTwo}{-0.401}
\newcommand{\StageThreePrimaryHiTwo}{0.024}
\newcommand{\StageThreePrimaryLoFour}{-0.398}
\newcommand{\StageThreePrimaryHiFour}{-0.008}
\newcommand{\StageThreePrimaryLoEight}{-0.429}
\newcommand{\StageThreePrimaryHiEight}{-0.050}
\newcommand{\StageThreePrimaryNegAssets}{8}
\newcommand{\StageThreePrimaryPosAssets}{4}
\newcommand{\StageThreePrimaryAssetMin}{-0.859}
\newcommand{\StageThreePrimaryAssetMax}{0.352}
\newcommand{\StageThreePrimaryAssetMinName}{BND}
\newcommand{\StageThreePrimaryAssetMaxName}{XLU}
\newcommand{\StageThreeMinimalEffect}{0.1}
\newcommand{\StageThreeBHPointMin}{-0.538}
\newcommand{\StageThreeBHPointMax}{-0.390}
\newcommand{\StageThreeGenRealAbsMax}{0.082}
\newcommand{\StageThreePortBH}{0.638}
\newcommand{\StageThreePortFixed}{0.540}
\newcommand{\StageThreePortBestSearch}{0.166}
\newcommand{\StageThreePortBestSearchArm}{GRU GP (sign-ablated)}
\newcommand{\StageThreeNonfinite}{43}
\newcommand{\StageThreeSelfCheckPrimaryStr}{$2.3\times10^{-15}$}

%% file: sections/core-00.tex
\begin{abstract}
In an adaptive search, backtest scores determine both which trading strategies to develop further and which one to select. If a synthetic market inherits an unusually high mean return from its fitting sample, can we correct the mean and simply re-score the strategies we kept? We study this question using genetic programming in \StageOneInstances{} independent simulated market instances across four environments. In both environments without a predictive signal, raising the mean return of the search paths increased the market exposure of selected strategies. Our planned test did not establish that mean shifts widened the performance advantage of a score designed to reward market timing. In a post hoc analysis, we adjusted each generator to the known market mean and compared two ways of selecting a strategy on the corrected paths. With weak predictability and no market premium, re-scoring the 64 retained strategies improved mean test Sharpe by \PBWeakTimingDeltaFixedMean{} over the original winner. Repeating the search with 2,048 proposal attempts improved it by \PBWeakTimingDeltaFullMean{}. The paired difference was \PBRMean{} (95\% interval $[\PBRLo,\,\PBRHi]$). Intervals included zero in the other three environments. The comparison captures both the change in available strategies and the extra work of searching again.
\keywords{Synthetic financial data\and Backtesting\and Strategy search\and Input uncertainty}
\end{abstract}

%% file: sections/core-01.tex
\section{Introduction}

Suppose the three years used to fit a market generator were unusually bullish. A strategy that stays invested may rank highly on paths resampled from those years even if it cannot anticipate price movements. Generating more paths can make that ranking more stable while preserving the error in the estimated mean.

We call the tendency of a generator to reproduce the average return of its fitting window \emph{drift inheritance}. The inherited mean can contain both a genuine market premium and sampling error. We call the difference between the generator's expected return and the true market mean the \emph{fitted-mean error}. Setting the generator mean to zero also removes any genuine premium.

Synthetic backtests are used to evaluate and select trading strategies~\cite{sun2022,koshiyama2021,lezmi2020}. In an adaptive search, the scores also shape which strategies get tried next. Genetic programming (GP), for example, modifies high-scoring rules and combines parts of them to create new ones~\cite{allen1999}. If a rising market favours rules that stay invested, those rules may supply the parents for later generations.

\begin{figure}[t]\centering
\includegraphics[width=147mm]{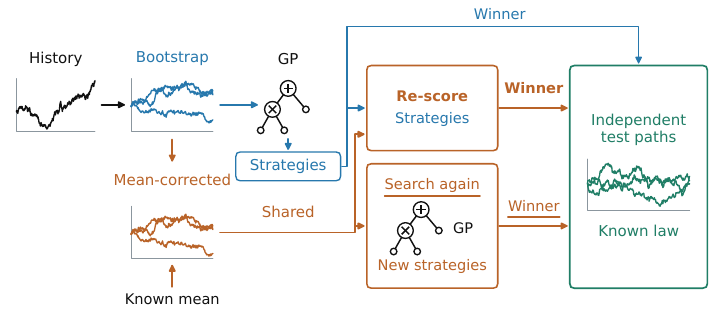}
\caption{The post-hoc correction audit. Genetic programming (GP) retains strategies on the original bootstrap paths (blue). We either \textbf{re-score} all retained strategies or \underline{search again} on the same mean-corrected paths (orange). The known market law supplies the correction target. All three winners are evaluated separately on independent paths from that law (green). The curves are illustrative. Figure~\ref{fig:auditcomparison} gives the search details.}\label{fig:overview}
\end{figure}

Now suppose we can correct the generator's mean. \emph{Can we recover the benefit of searching again just by re-scoring the strategies we kept?} Re-scoring can change the ranking of a shortlist, but it cannot bring back a discarded strategy or introduce one that the search never tried. Figure~\ref{fig:overview} shows the comparison. Both procedures use the same corrected paths. We evaluate each winner on the same independent test paths.

We use simulated markets because we know their long-run mean. First, we impose upward and downward shifts to see how selection responds. In markets without a predictive signal, the selected strategies hold more of the market after an upward shift. Whether a larger position helps depends on the return that the market actually offers.

We then revisit the same instances in two post hoc analyses. We correct each generator's own estimation error and repeat the search. We next ask how much of that change we could have achieved with the original shortlist alone. In the weak-signal environment without a premium, the gain in mean test Sharpe falls from \PBWeakTimingDeltaFullMean{} to \PBWeakTimingDeltaFixedMean{} when we restrict selection to that shortlist. In the other three environments the paired differences are less conclusive. These results motivate reporting the correction target, the eligible strategies and the search budget together.

%% file: sections/core-02.tex
\section{Related Work}\label{sec:related}
\input{related-work.tex}

%% file: related-work.tex
\paragraph{Backtesting after searching many strategies.}
The danger of selecting a rule because it performed well on the data used to find it is established. Brock et al.~\cite{brock1992} used bootstrap simulations to evaluate technical rules; Sullivan et al.~\cite{sullivan1999} subsequently evaluated a larger rule universe with an explicit correction for data snooping. White's Reality Check~\cite{white2000} tests whether the best encountered model improves on a benchmark. Bailey et al.~\cite{bailey2017pbo} estimate the probability of backtest overfitting, while the deflated Sharpe ratio~\cite{bailey2014dsr} and Harvey and Liu's backtesting framework~\cite{harvey2015} adjust performance assessment for selection. Arnott et al.~\cite{arnott2019} turn these concerns into a research protocol. These works motivate separating development from evaluation. We examine the additional error inherited from the historical mean of the simulated search market.

\paragraph{Synthetic markets as a search and evaluation environment.}
Sun and Lyuu~\cite{sun2022} already select trading strategies using GAN-generated paths and compare their assessment with Monte Carlo results in known geometric-Brownian-motion and autoregressive worlds. Koshiyama et al.~\cite{koshiyama2021} use conditional GAN samples for strategy calibration and combination; Lezmi et al.~\cite{lezmi2020} use market generators to examine distributions of backtest statistics. Research on financial synthetic data also addresses application-specific pitfalls~\cite{assefa2020}, temporal dependence through Quant GANs~\cite{quantgan2020}, and signature-based distributional comparison~\cite{ni2021}. DAT-CGAN~\cite{sun2023decision} aligns generator training with portfolio decisions. Zhang et al.~\cite{beyond2026} assess trading outcomes alongside stylised facts, Hashimoto et al.~\cite{hashimoto2026} study how generator--strategy compatibility affects deep hedging, and Xia et al.~\cite{xia2026} train trading policies against adversarial synthetic markets. We isolate the generated mean, separating its effect on selected exposure from its performance consequences under the known law.

\paragraph{More simulated paths do not create more historical information.}
Cetingoz and Lehalle~\cite{cetingoz2025} show why uncertainty in the original sample survives synthetic expansion. Their empirical comparison considers mean-reversion rules without strategy optimisation. We intervene on the fitted mean and follow adaptive strategy discovery. The wider simulation-optimization literature already studies decisions under uncertain estimated inputs. Song and Nelson~\cite{song2019} compare a finite set of systems while accounting for shared input uncertainty. Pearce and Branke~\cite{pearce2017} adapt Bayesian simulation optimization to uncertain inputs; Ungredda et al.~\cite{ungredda2022} jointly allocate effort to optimization and additional input-data collection. Our specific comparison holds the retained pool fixed or renews the search after the same mean correction.

\paragraph{Adaptive search makes the retained candidates part of the experiment.}
Searching noisy estimates can produce optimistic winners even when individual estimates are unbiased~\cite{smith2006}; model selection itself can overfit its evaluation criterion~\cite{cawley2010}. Adaptive data-analysis methods address the related problem of repeatedly consulting held-out data~\cite{dwork2015}. Trading-rule discovery has long used evolutionary search~\cite{allen1999}. We audit one fixed-budget GP implementation and its retained survivors, not every visited rule.

Lo's exposure--timing decomposition~\cite{lo2008} and the boundary weighting of moving-block resampling~\cite{kunsch1989} provide our accounting basis. We connect them to controlled drift interventions and the paired correction comparison; the empirical gap is post hoc and uses the known mean as an oracle.

\begin{table}[htbp]\centering\small
\caption{How the research question differs from adjacent work. The distinction concerns the object being evaluated, not a claim that prior methods are invalid.}\label{tab:related-map}
\begin{tabularx}{\linewidth}{@{}p{31mm}XX@{}}\toprule
Research line & Established focus & Question examined here\\\midrule
Backtest selection \cite{white2000,bailey2017pbo,bailey2014dsr,harvey2015} & Performance assessment after trying many rules & How the fitted search market's mean changes the rules chosen\\
Synthetic-market backtests \cite{sun2022,koshiyama2021,lezmi2020} & Strategy selection, calibration and robustness on generated paths & Mean-only intervention with separate known-law evaluation\\
Input uncertainty \cite{song2019,pearce2017,ungredda2022,cetingoz2025} & Decisions with uncertain inputs and additional data & Same mean correction, but retained candidates versus renewed search\\
Evolutionary rule discovery \cite{allen1999} & Adaptive construction of trading rules & Whether an audit restricted to survivors captures the same correction benefit\\\bottomrule
\end{tabularx}
\end{table}

%% file: sections/core-03.tex
\section{How Inherited Drift Enters a Backtest}\label{sec:mechanism}

\subsection{What the Strategy Controls}

The generator $G$ produces market-return paths; strategy $\pi$ reads price history and outputs a target position $q$. The target $q$, executed position $a$ and held position $h$ are all \emph{dimensionless, normalised position weights}, bounded by $[-1,1]$. Here $+1$ is fully long, $0$ is cash and $-1$ is fully short. A weight of $0.5$ earns half the market return before costs. Repeating a target maintains that weight rather than accumulating another position.

\begin{figure}[htbp]\centering
\includegraphics[width=150mm]{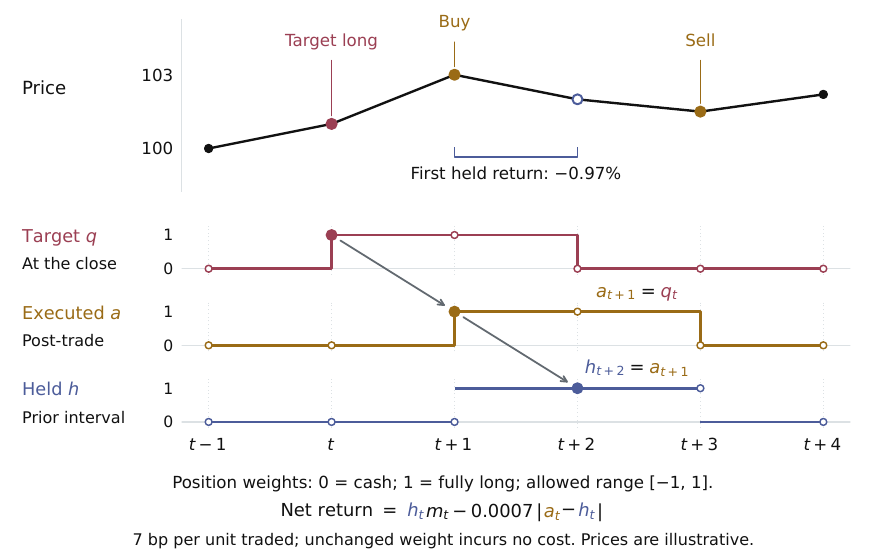}
\caption{From a target to a realised return on one shared timeline. The $q$ and $a$ steps show post-close weights; each $h$ segment covers the preceding return interval and its dot records the value at the interval end. Thus $a_{t+1}$ and $h_{t+2}$ describe the same physical holding. Burgundy marks targets $q$ (matching Fig.~\ref{fig:auditcomparison}), ochre marks execution $a$ and both trades, and indigo marks holdings $h$ and the return interval; black shows illustrative prices. The first held interval $(t+1,t+2]$ earns $-0.97\%$ before costs. Entry cost is paid at $t+1$; $m_t$ denotes the market's daily simple return.}\label{fig:execution}
\end{figure}

Under full target execution, the close-$t$ decision becomes the next close's executed position: $a_{t+1}=q_t$. This weight then earns the return from close $t+1$ to close $t+2$, so $h_{t+2}=a_{t+1}$. These equalities carry the same position value through different times; they do not equate a position with a return. Figure~\ref{fig:execution} marks the first held-return interval. Accounts start in cash and exit at the final close.

Costs are fixed at 7 basis points per unit traded: 5 for transactions and 2 for slippage. One basis point is $0.01\%$: cash to $+1$ costs $0.07\%$, reversal to $-1$ costs $0.14\%$, and an unchanged position costs nothing. These are assumptions, not estimated ETF execution costs.

Performance is net daily-return Sharpe: mean divided by standard deviation, times $\sqrt{252}$. The conventional 252 trading days per year set its reporting scale, separately from the 252-day path horizon. With serial correlation, this need not equal annual-return Sharpe \cite{lo2002}. Cash scores zero.

\subsection{Why Separate Holding the Market from Timing It?}\label{sec:accounting}

A strategy can earn money because the market rises while it holds a positive position, or because it increases its position before better returns and reduces it before worse returns. We call the first source \emph{exposure} and the second \emph{timing}. Timing here means alignment with subsequent returns, not the time at which an order is submitted.

Let $m_t$ be the market's daily simple return, $h_t$ the position held over that return, and bars denote averages over the $n$ evaluated days. Then
\begin{equation}\label{eq:decomp}
\begin{split}
\text{mean net return}={}&
\underbrace{\bar h\,\bar m}_{\text{exposure to the market mean}}
+\underbrace{\frac1n\sum_{t=1}^{n}(h_t-\bar h)(m_t-\bar m)}_{\text{timing: positions aligned with returns}}\\[-2pt]
&-\underbrace{\text{mean trading cost}}_{\text{cost of changing positions}}.
\end{split}
\end{equation}
This is the one-asset form of Lo's active--passive return decomposition \cite{lo2008}, an accounting identity. Raising the market mean can increase the first term without improving timing. Search can amplify this channel by selecting a rule with a larger average position.

Our \emph{original score} is the median, over generated paths, of the strategy's net Sharpe minus buy-and-hold's net Sharpe. Buy-and-hold means always target $+1$ under the same execution delay and entry/exit costs; it is not the raw market-return series. Subtracting its Sharpe does not in general remove exposure: each strategy's mean is divided by its own volatility. Appendix~\ref{app:accounting} details the accounting.

For comparison, the \emph{timing score} subtracts the exposure term $\bar h\bar m$ from mean net return, divides the remainder by the path's market-return standard deviation, and multiplies by $\sqrt{252}$. We again take the median across paths. Thus it rewards timing after costs, expressed per unit of market risk. It changes both the numerator and the risk normalisation of the original score; it is a diagnostic alternative whose usefulness must be tested. Removing the explicit mean term does not make an adaptive strategy invariant to changed prices, because its positions can change too.

For clarity, the two per-bank scores are
\begin{align}
\text{original score}(\pi)&=\operatorname{median}_{j}
 \{\SR_j(\pi)-\SR_j(\BH)\},\label{eq:original-score}\\
\text{timing score}(\pi)&=\operatorname{median}_{j}
 \left\{\sqrt{252}\,\frac{\overline{\nu}_{\pi,j}-\bar h_{\pi,j}\bar m_j}{s_{m,j}}\right\},\label{eq:timing-score}
\end{align}
where $j$ indexes a generated path, $\nu$ denotes the strategy's daily net return, and $s_{m,j}$ is the market-return standard deviation on that path. A bar means a time average on that path. These formulas define how candidates are ranked during search. Final test performance instead averages the winner's ordinary net Sharpe over new test paths; it does not report the timing score as an investment return.

\subsection{Why More Generated Paths Do Not Remove the Historical Mean}\label{sec:inheritance}

For resampling from $n_S$ fitting days, the inheritance can be written directly. Denote by $\mu_G$ the expected average daily return of a path drawn from the fitted generator $G$. Then
\begin{equation}\label{eq:weighted}
\mu_G=\sum_{j=1}^{n_S} w_jm_j,\qquad \sum_jw_j=1,
\end{equation}
where $m_j$ is a return in the fitting history and $w_j$ is its expected share of a generated path. Independent resampling gives every historical day the same weight. A moving-block bootstrap samples consecutive stretches to retain short-range dependence. Without wrapping from the end of the history to its beginning, interior days belong to more eligible blocks and generally receive more weight than boundary days \cite{kunsch1989}.

The generated mean is inherited from the fitting window; generating more paths does not create an independent mean estimate. We use this expression for the bootstrap correction, with the full-block and truncated-block details in Appendix~\ref{app:weights}. We do not extend this formula to neural generators.

Equation~\eqref{eq:decomp} motivates measuring exposure after a mean shift; Eq.~\eqref{eq:weighted} supplies the fitted mean to correct. Whether either intervention improves performance remains an empirical question.

%% file: sections/core-04.tex
\section{Study Method and Experimental Design}\label{sec:design}

\subsection{A Known Market Law Separates Selection from Evaluation}\label{sec:worlds}

We simulate two base market laws: independent returns with no predictive signal, and returns with weak lagged predictability. Each has a zero-mean and a positive-mean (\emph{market premium}) variant, giving the four environments in Table~\ref{tab:worlds}. Columns vary the premium within a base-law family. Rows change both predictability and distributional parameters, so they do not isolate the effect of signal alone. The equations below specify what each environment changes.

\begin{table}[htbp]\centering
\caption{Four market environments. $n$ counts independent instances. Comparisons between methods are paired within an instance; instances in different cells are independent.}\label{tab:worlds}
\begin{tabular}{@{}lcc@{}}\toprule
Base market law & No premium & Positive premium\\\midrule
Independent returns: no signal & $n=\StageOneIidNullN$ & $n=\StageOneIidPremiumN$\\
Lag-dependent returns: weak signal & $n=\StageOneWeakTimingN$ & $n=\StageOneWeakTimingPremiumN$\\\bottomrule
\end{tabular}
\end{table}

The no-signal base law is $x_t=0.02\tanh(\varepsilon_t)$, with independent standard-normal $\varepsilon_t$. The weak-signal base law is
\begin{equation}\label{eq:world}
x_t=0.03\tanh\!\left(\theta x_{t-2}/0.03+0.65\varepsilon_t\right),\qquad \theta\sim U(0.12,0.25)
\end{equation}
with $\theta$ drawn once per instance. The two-day lag makes the dependence available at the return the delayed strategy can earn. The $\tanh$ bounds simple returns at 2\% and 3\% in magnitude; these are bounds, not standard deviations. The factor 0.65 scales weak-signal innovations. These constants are design choices, not ETF estimates.

We generate the base returns $x_t$ first. In a premium environment we then add $0.6\hat\sigma_{\rm law}/\sqrt{252}$ to each base return, using a Monte Carlo estimate $\hat\sigma_{\rm law}$ of stationary daily volatility. The recursion in Eq.~\eqref{eq:world} uses the base returns before this addition. The premium raises the market's conventional Sharpe to approximately 0.6 and is present in both history and evaluation. By contrast, the shifts in Experiment~1 affect only the paths used for search. We convert the resulting simple returns $m_t$ to log returns $r_t=\log(1+m_t)$ for input. Each instance has 756 warm-up days before fitting.

The main generator is a nonwrapping moving-block bootstrap: it samples contiguous 20-day blocks from 756 fitting days, concatenates them and truncates each path to 252 days. Thirty-two such paths form the \emph{search bank}, on which candidate rules receive scores. The bootstrap resamples the fitting history; its scenarios are not forecasts conditioned on the last fitting-day state.

\begin{figure}[htbp]\centering
\includegraphics[width=132mm]{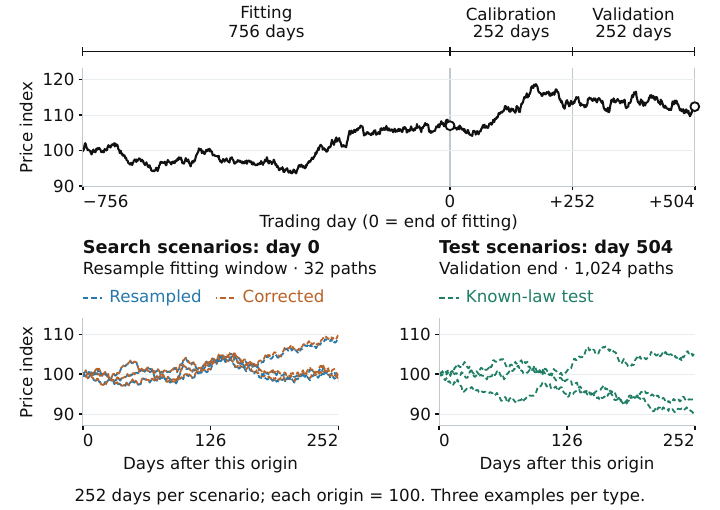}
\caption{The black line is one simulated historical sample, spanning fitting, calibration and validation. Only its fitting interval supplies the returns resampled into the blue search paths. Orange paths correct the mean of those same blue paths; green test paths are independently sampled from the known law at validation end. Each lower axis spans 252 days from its own origin, with prices indexed to 100. Prices are illustrative; bootstrap scenarios are not conditional forecasts.}\label{fig:design}
\end{figure}

Figure~\ref{fig:design} separates historical intervals (top) from generated scenarios (bottom). Fitting ends at day 0, calibration at 252 and validation at 504. Search scenarios use the fitting-end feature history; test scenarios use the validation-end history and state. Each lower axis counts 252 days from its own origin; those origins are 504 trading days apart. Calibration and validation support auxiliary controls and do not choose the main winner.

Within each instance we evaluate every winner on the same 1,024 independent test paths from the known market law (Figs.~\ref{fig:design}--\ref{fig:auditcomparison}). We average each winner's net Sharpe across these paths. Only the market instances count as independent observations for inference. The test paths play no role in selection or in estimating the correction target. All \StageOneInstances{} formal instances are included. Sample-size planning used separate pilot instances (Appendix~\ref{app:worlds}).

\subsection{How Genetic Programming Searches for a Trading Rule}\label{sec:gp}

We use \emph{genetic programming} (GP) to search over expression trees. Leaves read six causal features: 1/5/20-day returns, 20-day volatility and 20/60-day trends, scaled by trailing 60-day volatility. Internal nodes apply arithmetic, comparisons, conditional choices, lags or rolling statistics. Evaluating a tree yields a target position, clipped to $[-1,1]$ and executed as in Fig.~\ref{fig:execution}.

\begin{figure}[htbp]\centering
\includegraphics[width=148mm]{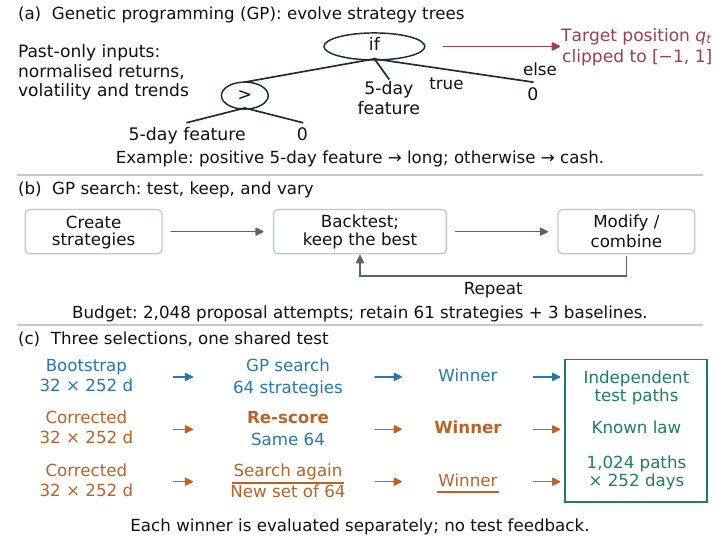}
\caption{Genetic programming constructs a trading strategy, evolves candidates and retains the final set. The target $q_t$ matches Fig.~\ref{fig:execution}. As in Fig.~\ref{fig:overview}, blue marks original selection, orange marks the corrected procedures and green marks their common independent test paths. Re-scoring evaluates all 64 survivors without proposing new strategies. The tree is illustrative.}\label{fig:auditcomparison}
\end{figure}

Figure~\ref{fig:auditcomparison} shows the search. Each candidate is scored on the 32 paths using Sect.~\ref{sec:accounting}'s original or timing score. High-scoring candidates supply parents. Mutation replaces part of a tree; crossover combines parts of two parents. The budget is 128 initial candidate proposals plus four rounds of 480: 2,048 attempts in total, including invalid and duplicate proposals. Trees have at most 31 nodes and depth 6. The final pool contains 61 ranked searched rules plus buy-and-hold, cash and a volatility-targeted long rule. The main winner has the highest search score, not the highest validation return. Appendix~\ref{app:implementation} gives the remaining details.

\subsection{Experiment 1: Does Changing the Generated Mean Change Selection?}\label{sec:intervention}

We add the same constant to every scored daily simple return in a search bank, or subtract it, leaving the unshifted bank as a reference. This changes the mean without changing the variance or centred dependence pattern of those returns; the preceding feature history is unchanged. The purpose is to isolate the search's response to average return, rather than to compare unrelated market samples.

The daily adjustment is $0.6s/\sqrt{252}$, where $s$ is the pooled daily-return standard deviation of the unshifted bank. Thus the three settings are a downward shift, no shift and an upward shift, separated by $0.6$ on an annualised mean-to-volatility scale. For illustration only, if $s=1\%$ per day, one shift is about 3.78 basis points per day. The factor $0.6$ is a fixed experimental strength, not an estimated market bias or an optimised correction. Its role is to create a comparable perturbation across banks with different volatilities.

We rerun GP under both scores at all three shifts, sharing paths and search random streams for paired comparisons. Outcomes are the selected rule's mean position and test Sharpe on evaluation paths: changing what it holds can be distinguished from choosing a worse strategy.

Our planned primary test concerns the \StageOneWeakTimingN{} instances with weak predictability and no premium. Suppose the timing score already selects better strategies on the unshifted paths. Does imposing a shift widen its lead? We measure the lead in test Sharpe without a shift and subtract its average value under the two shifts. This difference, $D$, is negative when the lead widens (Appendix~\ref{app:inference}).

\subsection{Experiment 2: Correct the Mean, or Remove It?}\label{sec:correction}

Shifting a bank is an intervention; correcting it requires a target mean. In simulation, the known long-run mean supplies an oracle target. The blue-to-orange transformation in Fig.~\ref{fig:design} adds the known mean minus the generator's expected mean to every daily simple return, then reruns search. It retains the sampled fluctuations and preceding feature history. It does not use future evaluation returns or their sample mean.

\begin{equation}\label{eq:mean-correction}
m_t^{\mathrm{corrected}}=m_t^{\mathrm{original}}+(\mu_\star-\mu_G).
\end{equation}
Here $\mu_\star$ is the known mean of the simulation law; $\mu_G$ is the fitted generator mean from Eq.~\eqref{eq:weighted}. For example, if a generator has mean 5 basis points per day and the known law has mean 2, correction subtracts 3; full mean removal subtracts 5. These illustrative numbers are not experimental estimates.

For comparison, subtracting half the fitted mean halves both the premium and the fitting error in the generator's expected return. Subtracting the entire fitted mean sets its expected return to zero. Full removal therefore coincides with correction only when the true premium is zero.

\subsection{Experiment 3: Re-score the Existing Rules, or Search Again?}\label{sec:audits}

The original search and the search on corrected paths start from the same initial proposals and use the same random seed. A change in scores can change the parents chosen by GP and therefore the strategies proposed later. Each search has its own budget of 2,048 attempts and retains 64 strategies.

We take the original shortlist and score all 64 strategies on the corrected paths. We then compare its winner with the winner from the search on those same corrected paths (Fig.~\ref{fig:auditcomparison}c). Both use the original scoring rule. Each gain is measured against the winner of the uncorrected search. The difference in gains is thus the difference between the two winners' test Sharpes. As a diagnostic, we also score the new shortlist on the uncorrected paths (Appendix~\ref{app:crossscore}).

\subsection{Which comparisons were planned?}\label{sec:inference}

We fixed the code, sample sizes, primary contrast, thresholds and testing order for Experiment~1 in a timestamped internal record before the formal run. The record was not a public preregistration.

Experiments~2 and~3 are post hoc analyses of the same instances. We knew the results of both searches before we scored each shortlist on the other set of paths. We fixed the resulting selections before retrieving their test outcomes. We report descriptive, two-sided 95\% paired Student-$t$ intervals across instances. Appendix~\ref{app:inference} gives the testing rules and Appendix~\ref{app:repro} the chronology.

\input{sections/design-detail.tex}

%% file: sections/design-detail.tex
\subsection{What the Main Numerical Choices Mean}\label{sec:parameters}

Table~\ref{tab:parameters} summarises the design choices. Two settings happen to use 252 days. One sets the reporting scale for Sharpe and the other sets the length of each scenario. They can be varied independently.

\begin{table}[htbp]\centering\small
\caption{Core settings of the controlled study. Trading days are the time unit.}
\label{tab:parameters}
\setlength{\tabcolsep}{4pt}\renewcommand{\arraystretch}{1.16}
\begin{tabularx}{\textwidth}{@{}>{\raggedright\arraybackslash}p{0.23\textwidth}>{\raggedright\arraybackslash}p{0.19\textwidth}>{\raggedright\arraybackslash}X@{}}
\toprule
Setting & Value & Role and reason \\
\midrule
Warm-up and fitting & 756 days each & Warm-up provides preceding history; the fitting window is a fixed three-year convention. Only fitting returns train the main bootstrap. \\
Calibration and validation & 252 days each & Separate one-year intervals used by auxiliary controls. They do not select the main controlled-study winner. \\
Generated path length & 252 days & A fixed one-year scenario horizon for both search and evaluation. Search and test have different origins. \\
Bootstrap block length & 20 days & Retains local sequences while resampling; a fixed design choice, not an estimated dependence horizon. \\
Search bank & 32 paths & The finite bank on which GP ranks candidates. More paths would reduce sampling noise, not replace the fitting history. \\
Evaluation bank & 1,024 paths & Shared by compared winners within an instance. The saved Monte Carlo check assesses precision at this bank size. \\
Search budget & 2,048 attempts & 128 initial proposals plus four rounds of 480. Invalid or duplicate proposals still consume attempts. \\
Tree limits & 31 nodes; depth 6 & Bound expression complexity under the same grammar and budget. \\
Retained pool & 64 rules & The best 61 searched rules and three built-in rules. This is the pool used by the fixed-pool audit. \\
Mean intervention & $-0.6,0,+0.6$ & Fixed shifts on the annualised mean-to-volatility scale; comparable across banks with different volatility. \\
Positive market premium & Approximately 0.6 & A separate law-level setting on the same scale, present in both history and test data. \\
Trading cost & 7 bp per unit traded & Five bp of transaction cost plus two bp of slippage; a common assumed charge. \\
Sharpe reporting & Multiply by $\sqrt{252}$ & Conventional scaling of daily mean divided by daily standard deviation. \\
\bottomrule
\end{tabularx}
\end{table}

Sample sizes serve a different purpose. Four development instances per environment supplied paired standard deviations; planning used their 80\% upper confidence bounds and targeted roughly 80\% power for a 0.1 Sharpe effect in each designated comparison. This gave \StageOneWeakTimingN{}, \StageOneIidPremiumN{} and \StageOneWeakTimingPremiumN{} instances for the primary and two gated comparisons. The \StageOneIidNullN{} no-signal/no-premium instances were a separate resource allocation for exposure tests. Development instances are excluded. Four-instance pilots give uncertain variance estimates, so the resulting targets describe planning assumptions rather than guaranteed power; they are not the power of the whole testing chain.

\subsection{Which Part of the Procedure Changes?}\label{sec:methodcomparison}

Table~\ref{tab:methodcomparison} distinguishes changes to the data, the score and the set of eligible strategies. The first six rows involve a search. The last two rows reuse a shortlist. All procedures preserve the history preceding the generated paths, so early rolling features still draw on the end of the fitting window.

\begin{table}[htbp]\centering\small
\caption{How each procedure selects a strategy. Both forms of oracle correction require the known simulation mean. All selected strategies face the same independent test within an instance.}
\label{tab:methodcomparison}
\setlength{\tabcolsep}{4pt}\renewcommand{\arraystretch}{1.17}
\begin{tabularx}{\textwidth}{@{}>{\raggedright\arraybackslash}p{0.20\textwidth}>{\raggedright\arraybackslash}X>{\raggedright\arraybackslash}p{0.15\textwidth}>{\raggedright\arraybackslash}p{0.21\textwidth}@{}}
\toprule
Procedure & Search-bank treatment & Score & Candidate set \\
\midrule
Original search & Keep the generated returns & Original & Run GP \\
Timing-score search & Keep the generated returns & Timing & Run GP \\
Half-mean removal & Subtract half the generator's expected mean & Original & Run GP \\
Full mean removal & Subtract the generator's expected mean & Original & Run GP \\
Fitted-mean oracle correction & Shift the generator's expected mean to the known law mean & Original & Run GP again \\
Realised-bank oracle correction & Shift the finite bank's realised mean to the known law mean & Original & Run GP again \\
Re-scoring & Use the same paths as for fitted-mean correction & Original & Re-score the original 64 strategies \\
Cross-check & Use the original paths & Original & Re-score the renewed shortlist \\
\bottomrule
\end{tabularx}
\end{table}

Correcting the generator's expected mean leaves sampling variation across the 32 paths. Correcting their realised average removes that variation in the mean as well. Neither correction uses test outcomes.

%% file: sections/core-05.tex
\section{Experiment 1: Mean Intervention and Selected Strategies}\label{sec:results}

\subsection{Changing the Mean Changes What the Search Holds}

\begin{figure}[htbp]\centering
\includegraphics[width=150mm]{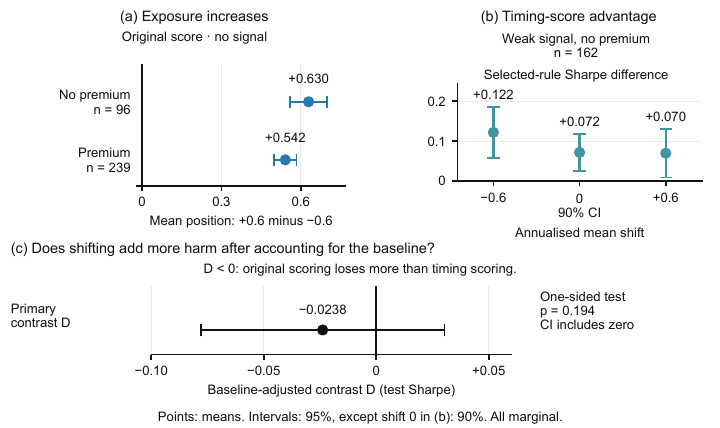}
\caption{Experiment 1 separates exposure response from performance harm. (a) Upward-minus-downward selected exposure. (b) Timing-score minus original-score test Sharpe in the weak-signal/no-premium environment ($n=162$). The horizontal axis in (b) marks zero difference. (c) The baseline-adjusted primary contrast $D$, where a negative value indicates additional harm. Intervals are 95\%, except the explicitly marked 90\% unshifted interval in (b). The primary interval includes zero.}\label{fig:interventionresults}
\end{figure}

Figure~\ref{fig:interventionresults}a shows that moving from the downward to the upward shift increases the original-score winner's average position by \StageOnePTwoAIidNullMean{} in the no-signal/no-premium environment and by \StageOnePTwoAIidPremiumMean{} in the no-signal/premium environment. The response is positive in \StageOnePTwoAIidNullShare\% and \StageOnePTwoAIidPremiumShare\% of instances, respectively. Both planned exposure-response tests pass. These percentages describe the direction across instances; they do not mean that each individual instance has a statistically significant effect.

The performance consequences differ. Without a true premium, the upward-shift and downward-shift winners' test-Sharpe difference is \StageOnePTwoEIidNullMean{} (90\% interval $[\StageOnePTwoEIidNullLo,\StageOnePTwoEIidNullHi]$), meeting the planned equivalence margin of $\pm0.1$. With a premium, the difference is \StageOnePTwoFIidPremiumMean{} (95\% interval $[\StageOnePTwoFIidPremiumLo,\StageOnePTwoFIidPremiumHi]$). This is consistent with greater exposure being useful when the market offers a genuine premium. Thus sensitivity to drift is not, by itself, evidence of harmful selection.

The timing score also changes positions: its mean absolute exposure responses are \StageOnePTwoCIidNullMean{} and \StageOnePTwoCIidPremiumMean{}. Neither meets the planned criterion of less than $0.1$. Removing the explicit exposure term therefore does not make the selected strategy insensitive to the intervention.

\subsection{The Primary Test Does Not Establish Additional Harm}

We now turn from the two no-signal environments in Fig.~\ref{fig:interventionresults}a to the \StageOneWeakTimingN{} instances with weak predictability and no premium in panels (b) and (c). Even without a shift, the timing-score winner led the original-score winner by \StageOnePThreeAMean{} in mean test Sharpe. Its lead was \StageOnePThreeCMean{} after a downward shift and \StageOnePThreeBMean{} after an upward shift. Using the rounded values in Table~\ref{tab:primarycomplete}, the planned contrast is
\[
D \simeq \underbrace{\StageOnePThreeAMean}_{\text{unshifted lead}}
       -\underbrace{(\StageOnePThreeCMean+\StageOnePThreeBMean)/2}_{\text{mean lead after shifting}}
       =-0.024.
\]
The estimate from the underlying paired observations was $\StageOnePrimaryMean$ (95\% interval $[\StageOnePrimaryLo,\StageOnePrimaryHi]$, one-sided $p=\StageOnePrimaryP$). The evidence does not establish that the shifts widened the lead. Under the planned testing order, the two follow-up tests therefore remained closed.

\input{sections/primary-detail.tex}

%% file: sections/primary-detail.tex
\subsection{The Planned Comparisons in Full Context}\label{sec:primarydetail}

Tables~\ref{tab:exposurecomplete} and~\ref{tab:primarycomplete} report the numerical comparisons behind Experiment 1. Their decisions refer to the question fixed before the run: a positive effect, equivalence within a margin, or an upper bound. They are therefore not interchangeable labels for whether an interval happens to include zero. Appendix~\ref{app:primaryregistry} lists all \StageOneMembers{} frozen statements, including the additional mechanism tests and the two closed gates.

\begin{table}[htbp]\centering\small
\caption{Exposure and performance responses to moving from the downward to the upward shift. Means and intervals are paired across instances. Equivalence uses a 90\% interval; the other displayed intervals are 95\%. Decisions retain the frozen tests with Holm adjustment.}
\label{tab:exposurecomplete}
\setlength{\tabcolsep}{4pt}\renewcommand{\arraystretch}{1.2}
\begin{tabularx}{\textwidth}{@{}>{\raggedright\arraybackslash}X>{\raggedright\arraybackslash}p{0.23\textwidth}>{\raggedright\arraybackslash}p{0.26\textwidth}>{\raggedright\arraybackslash}p{0.17\textwidth}@{}}
\toprule
Planned question & Environment & Mean [interval] & Decision \\
\midrule
Original-score exposure increases by more than 0.3; more than 75\% respond positively & No signal, no premium; $n=\StageOneIidNullN$ & \StageOnePTwoAIidNullMean{} [\StageOnePTwoAIidNullLo, \StageOnePTwoAIidNullHi]; \StageOnePTwoAIidNullShare\% positive & Confirmed \\
Same exposure question & No signal, premium; $n=\StageOneIidPremiumN$ & \StageOnePTwoAIidPremiumMean{} [\StageOnePTwoAIidPremiumLo, \StageOnePTwoAIidPremiumHi]; \StageOnePTwoAIidPremiumShare\% positive & Confirmed \\
Timing-score mean absolute exposure change is below 0.1 & No signal, no premium; $n=\StageOneIidNullN$ & \StageOnePTwoCIidNullMean{} [\StageOnePTwoCIidNullLo, \StageOnePTwoCIidNullHi] & Not confirmed \\
Same absolute-response question & No signal, premium; $n=\StageOneIidPremiumN$ & \StageOnePTwoCIidPremiumMean{} [\StageOnePTwoCIidPremiumLo, \StageOnePTwoCIidPremiumHi] & Not confirmed \\
Original-score test-Sharpe change is equivalent within $\pm0.1$ & No signal, no premium; $n=\StageOneIidNullN$ & \StageOnePTwoEIidNullMean{} [\StageOnePTwoEIidNullLo, \StageOnePTwoEIidNullHi] (90\%) & Equivalent within the margin \\
Original-score test-Sharpe change is positive & No signal, premium; $n=\StageOneIidPremiumN$ & \StageOnePTwoFIidPremiumMean{} [\StageOnePTwoFIidPremiumLo, \StageOnePTwoFIidPremiumHi] & Confirmed \\
\bottomrule
\end{tabularx}
\end{table}

\begin{table}[htbp]\centering\small
\caption{Test Sharpe in the weak-signal environment without a premium ($n=\StageOneWeakTimingN$). The first three rows give the timing-score winner's lead over the original-score winner. The last row subtracts the average shifted lead from the unshifted lead, so a negative value indicates a wider lead after shifting. The first three $p$-values are Holm-adjusted. The primary $p$-value is one-sided.}
\label{tab:primarycomplete}
\setlength{\tabcolsep}{4pt}\renewcommand{\arraystretch}{1.2}
\begin{tabularx}{\textwidth}{@{}>{\raggedright\arraybackslash}X>{\raggedright\arraybackslash}p{0.27\textwidth}>{\raggedright\arraybackslash}p{0.15\textwidth}>{\raggedright\arraybackslash}p{0.18\textwidth}@{}}
\toprule
Comparison and planned question & Mean [interval] & $p$ & Decision \\
\midrule
Downward shift: timing-score advantage $>0$ & \StageOnePThreeCMean{} [\StageOnePThreeCLo, \StageOnePThreeCHi] (95\%) & \StageOnePThreeCPHolm & Confirmed \\
No shift: equivalence within $\pm0.1$ & \StageOnePThreeAMean{} [\StageOnePThreeALo, \StageOnePThreeAHi] (90\%) & \StageOnePThreeAPHolm & Not confirmed \\
Upward shift: timing-score advantage $>0$ & \StageOnePThreeBMean{} [\StageOnePThreeBLo, \StageOnePThreeBHi] (95\%) & \StageOnePThreeBPHolm & Confirmed \\
Primary: additional shift-related harm to original scoring, $D<0$ & \StageOnePrimaryMean{} [\StageOnePrimaryLo, \StageOnePrimaryHi] (95\%) & \StageOnePrimaryP & Not confirmed \\
\bottomrule
\end{tabularx}
\end{table}

At zero shift the planned question was whether the difference lay within $\pm0.1$. The 90\% interval extends above $+0.1$, so the data do not establish equivalence. The primary interval, in turn, allows for either a widening or a narrowing of the lead.

The full registry in Appendix~\ref{app:primaryregistry} distinguishes the \StageOneConfirmed{} confirmed statements, the \StageOneNotConfirmed{} unconfirmed statements and the \StageOneGateClosed{} follow-ups that the testing order left untested.

Additional frozen checks provide context. For fifteen fixed rules per instance, three of four slope-response statements are confirmed. All \StageOnePFourNiTotal{} planned timing-component non-inferiority comparisons pass with margin 0.1, whereas none of the \StageOnePFourLossTotal{} claims of a timing-component loss greater than 0.1 passes. In observational regressions, the original-score winner's exposure rises with fitted-mean error (slope \StageOnePFiveASlope{}, HC3 SE \StageOnePFiveASe{}); the timing-score slope is \StageOnePFiveBSlope{} (SE \StageOnePFiveBSe{}) and meets the planned equivalence margin. 

For the primary endpoint, saved root-mean-square Monte Carlo error is \StageOneMcsePrimaryRms{}, compared with between-instance SD \StageOneMcsePrimarySd{}. This check addresses the precision of finite-path evaluation; the uncertainty about the population-average contrast is reported by its interval across independent instances. A larger evaluation bank alone would not supply more independent market histories.

%% file: sections/core-06.tex
\section{Experiment 2: Correcting Error versus Removing the Mean}\label{sec:correction-results}

Zero imposed shift does not mean zero fitting error. In Experiment~1 we added shifts of a fixed size and compared two scoring rules. Here we keep the scoring rule fixed and correct each generator towards the known market mean. Both the size and direction of the correction depend on that instance's fitting error.

One planned association test links the two questions. Within environments, larger absolute fitting errors were weakly associated with larger gains from correcting the mean and repeating the search (rank statistic $0.1154$, Holm-adjusted $p=0.0024$, Table~\ref{tab:registryp5}). We now examine the changes in each environment in a post hoc analysis.

Correcting the fitted mean before searching increases test Sharpe by \FitMeanDeltaFitMean{} on average in the weak-signal/no-premium environment (95\% interval $[\FitMeanDeltaFitLo,\FitMeanDeltaFitHi]$). The interval crosses the $+0.1$ reference used to judge a material gain, so it does not establish an improvement larger than that reference. The result is also heterogeneous: \FitMeanDeltaFitSharePos\% improve, while \FitMeanDeltaFitShareBelow\% lose more than $0.1$.

\begin{figure}[htbp]\centering
\includegraphics[width=150mm]{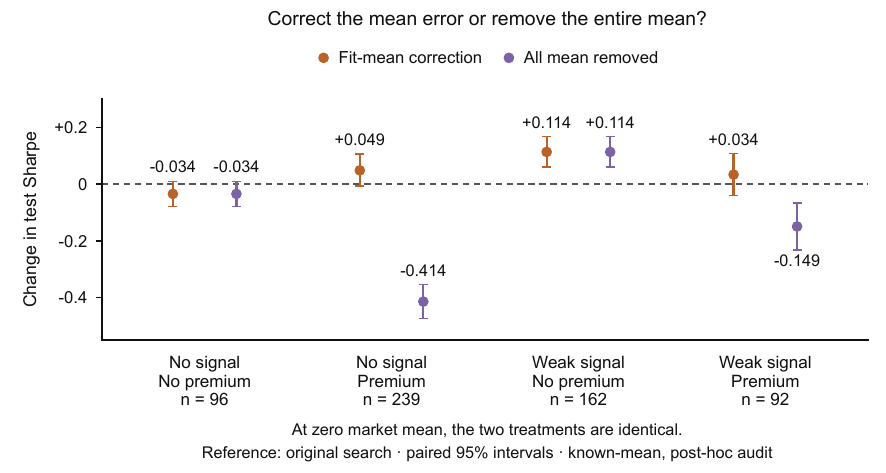}
\caption{Experiment 2 (known-mean, post-hoc). Each group is an independent market environment, with separate point estimates for fit-mean correction (orange) and full mean removal (purple). Values are test-Sharpe changes from original search after rerunning GP; whiskers are paired 95\% $t$ intervals. At zero market mean the treatments coincide; their identical estimates are horizontally offset for visibility. The model families differ in more than predictive signal alone.}\label{fig:meancorrection}
\end{figure}

Why preserve the premium? In the two premium environments, removing the entire fitted mean changed mean test Sharpe by $\FitMeanIidPremiumDemeanedMean$ without a predictive signal and by $\FitMeanWeakTimingPremiumDemeanedMean$ with a weak signal (Fig.~\ref{fig:meancorrection}). Both intervals lie below zero. Correcting only the fitting error preserved the premium, and both intervals for the change in test Sharpe included zero. Figure~\ref{fig:extended-means} and Table~\ref{tab:extended-mean-treatments} give all five alternatives.

%% file: sections/core-07.tex
\section{Experiment 3: Re-scoring versus Renewed Search}

How much of the $\PBWeakTimingDeltaFullMean$ gain in Experiment~2 could we recover by re-scoring the original shortlist? We reused the same two searches and the same \PBWeakTimingN{} instances with weak predictability and no premium. The new step was to rank the original 64 strategies on the corrected paths.

\begin{figure}[htbp]\centering
\includegraphics[width=150mm]{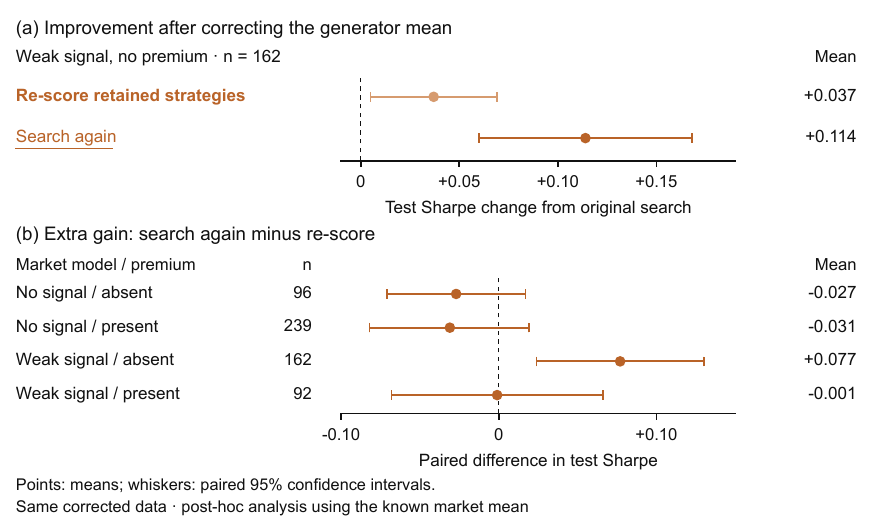}
\caption{Post-hoc correction audit. Top: test-Sharpe improvement in the weak-signal/no-premium environment. Bottom: renewed search minus re-scoring in all four environments. Both use the same corrected data. Points average within-instance differences; whiskers are paired 95\% $t$ intervals. The sample size $n$ counts independent instances. Positive bottom-panel values favor renewed search.}\label{fig:auditresults}
\end{figure}

Re-scoring improved mean test Sharpe by $\PBWeakTimingDeltaFixedMean$ over the original winner. Repeating the search improved it by $\PBWeakTimingDeltaFullMean$ over that same winner. The paired difference was $\PBRMean$ (95\% interval $[\PBRLo,\PBRHi]$, Fig.~\ref{fig:auditresults}). Intervals for the difference included zero in the other three environments. These separate intervals do not establish that the effect varies by environment.

\input{sections/pool-detail.tex}
\input{sections/extended-gap-figure.tex}
\FloatBarrier
\input{sections/extensions.tex}

%% file: sections/pool-detail.tex
\subsection{Which strategies were available after correction?}

In a post hoc check, we matched the winning program from each repeated search against the 64 strategies on the original shortlist. In 588 of \StageOneInstances{} instances, re-scoring could not select that program because it was missing from the list. The original search may have discarded it or never tried it. We matched program fingerprints, so different programs could still produce identical trades.

What if we ranked the new shortlist on the original paths? This fourth selection completes the comparison in Table~\ref{tab:pool-levels}.

\begin{table}[htbp]\centering\small
\caption{Mean test Sharpe of the selected strategies. Within each shortlist, the two columns indicate whether ranking used the original or corrected paths. Bold marks the largest observed mean in each row. The last column counts instances in which the renewed-search winner was absent from the original shortlist.}\label{tab:pool-levels}
\setlength{\tabcolsep}{4.5pt}
\begin{tabular*}{\linewidth}{@{\extracolsep{\fill}}lrrrrr@{}}\toprule
& \multicolumn{2}{c}{Original shortlist} & \multicolumn{2}{c}{Renewed shortlist} & Winner absent\\
\cmidrule(lr){2-3}\cmidrule(lr){4-5}
Environment & Original & Corrected & Original & Corrected & from original list\\\midrule
No signal, no premium & $\mathbf{\PBIidNullYZeroZeroMean}$ & $\PBIidNullYZeroOneMean$ & $\PBIidNullYOneZeroMean$ & $\PBIidNullYOneOneMean$ & 95/96\\
No signal, premium & $\PBIidPremiumYZeroZeroMean$ & $\mathbf{\PBIidPremiumYZeroOneMean}$ & $\PBIidPremiumYOneZeroMean$ & $\PBIidPremiumYOneOneMean$ & 239/239\\
Weak signal, no premium & $\PBWeakTimingYZeroZeroMean$ & $\PBWeakTimingYZeroOneMean$ & $\PBWeakTimingYOneZeroMean$ & $\mathbf{\PBWeakTimingYOneOneMean}$ & 162/162\\
Weak signal, premium & $\PBWeakTimingPremiumYZeroZeroMean$ & $\PBWeakTimingPremiumYZeroOneMean$ & $\mathbf{\PBWeakTimingPremiumYOneZeroMean}$ & $\PBWeakTimingPremiumYOneOneMean$ & 92/92\\
\bottomrule\end{tabular*}
\end{table}

In the weak-signal environment without a premium, strategies chosen from the renewed shortlist averaged $\PBWeakTimingYOneZeroMean$ in test Sharpe even when we ranked them on the original paths. Switching to corrected paths within that shortlist changed the mean by $\PBWeakTimingCtxMean$ (95\% interval $[\PBWeakTimingCtxLo,\PBWeakTimingCtxHi]$, computed before rounding). This pattern is consistent with a role for candidate availability. The comparison leaves open how much of the gap comes from generating new proposals, discarding earlier candidates or spending more computation.

With a premium and no signal, re-scoring gave the highest observed mean. Appendix~\ref{app:pool-tables} reports all paired contrasts.

%% file: sections/extended-gap-figure.tex
\subsection{Instance-level variability}

\begin{figure}[tb]\centering

\includegraphics[width=150mm]{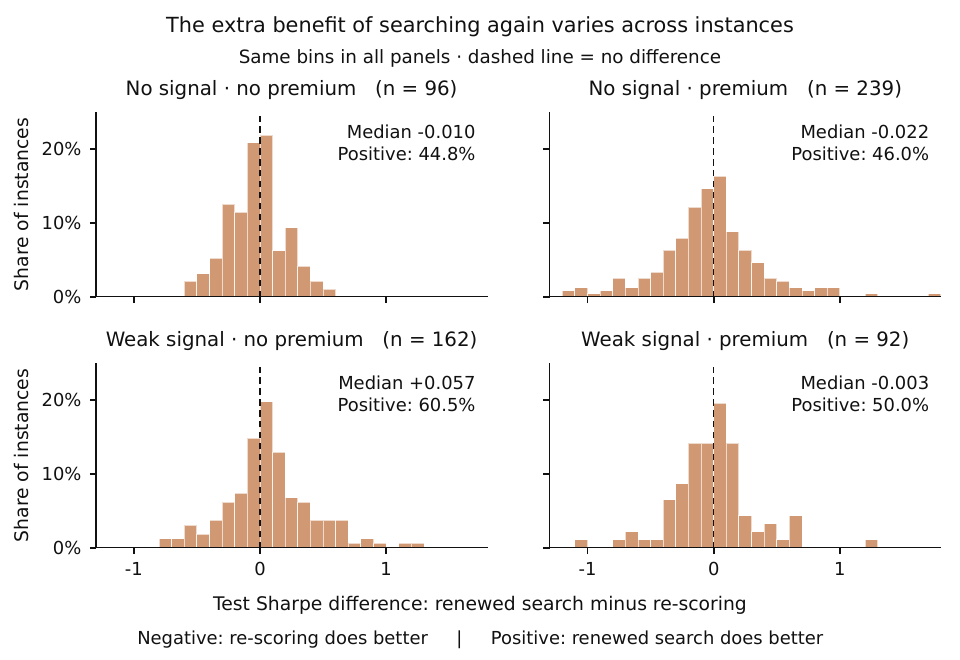}

\caption{Distribution of the individual test-Sharpe differences: renewed search minus re-scoring. Each bar gives the percentage of instances in a 0.1-wide interval; all four panels use the same bins and axes. The dashed line marks zero. Annotations give the median and the fraction with a positive difference. All 589 recorded instances are included. The histograms describe variation across instances; they are not confidence intervals.}

\label{fig:extended-pool-distribution}\end{figure}

In the weak-signal environment without a premium, all \PBWeakTimingN{} renewed-search winners were absent from their original shortlists. Yet renewed search achieved higher test Sharpe in only 98 instances (\PBRSharePos\%) and lower test Sharpe in 64 (Fig.~\ref{fig:extended-pool-distribution}). The median paired difference was $\PBRMedian$ and the standard deviation was $\PBRSd$. Re-scoring alone kept the original winner in \PBWeakTimingSameAA{} of the \PBWeakTimingN{} instances. Changing which program wins and improving its performance are separate outcomes.

%% file: sections/extensions.tex
\section{Further Tests of Exposure and Strategy Selection}\label{sec:extended-evidence}

The following studies ask how fitting history, proposed edits, market dynamics and the choice of generator affect strategy selection. They use fresh simulated instances under separate plans. None repeats the comparison between re-scoring and renewed search on new instances. Table~\ref{tab:extension-coverage} summarises the available evidence. A trigger specified before the main results determined which extensions would run.

\input{sections/coverage-table.tex}

\subsection{Does a Longer Fitting History Reduce the Drift Component?}\label{sec:history-length}

A longer history should reduce sampling variation in an independent sample mean. That argument alone does not establish how the score of an adaptively selected trading rule scales: the chosen rule and its exposure can change with the history. We therefore repeated the original-score and timing-score searches with 63, 252 and 756 fitting days, using \StageTwoCOnePerWorld{} instances in each of the no-signal/no-premium and weak-signal/no-premium environments. This gives \StageTwoCOneCells{} search cells across \StageTwoCOneInstances{} instances.

For each selected strategy, we measure how much the market mean contributes to its Sharpe difference from buy-and-hold on the unshifted search paths. Even when the true mean is zero, the fitted sample and the paths drawn from it can have nonzero means. Appendix~\ref{app:length-definition} gives the calculation.

For the original-score winners we compare the dispersion of this component across instances at each fitting length with its dispersion at 252 days. We divide that ratio by the sampling prediction $\sqrt{252/n_S}$. A value of one matches the prediction. Four equivalence tests use the band $[1/1.3,1.3]$. For the timing-score winners, six tests ask whether the average component lies within $\pm0.1$ Sharpe units.

None of the ten equivalence statements is confirmed after Holm adjustment. All four ratio point estimates fall inside the designated band, but their intervals are too wide to establish that degree of agreement. In the no-signal environment with 756 fitting days, the timing winner's mean component is \StageTwoCOneTIidNullSevenFiftySixMean{} with interval $[\StageTwoCOneTIidNullSevenFiftySixLo,\StageTwoCOneTIidNullSevenFiftySixHi]$. Thus the results do not establish either the proposed scaling law for searched rules or a negligible inherited component for timing-selected rules. Table~\ref{tab:history-length-results} reports all ten estimates, including the inconclusive ones.

\subsection{Do Evidence-Guided Language-Model Edits Transfer to New Data?}\label{sec:language-proposals}

The main search modifies strategies mechanically. In a separate study, we asked whether a language model could use past edits to propose better ones. We compared its edits with matched random edits and a mechanical proposer on \StageTwoBInstances{} fresh instances. Here we measured the effect of an edit over \StageTwoBCThreeLength{} days using median relative Sharpe. The three planned tests in the weak-signal group did not establish a benefit from the numerical evidence. Appendix~\ref{app:edits} gives the design, results and uncertainty.

\subsection{Other Market Laws and a Neural Generator}\label{sec:other-generators}

\paragraph{Other market laws.}
To inspect dependence on the simulated environment, the same six-cell comparison---three mean shifts under two scoring objectives---was run on volatility-null, reversal, nonlinear and structural-break laws. Each law had \StageTwoCTwoPerLaw{} planned instances. All \StageTwoCTwoInstances{} ran; \StageTwoCTwoValidTotal{} produced a defined primary contrast and \StageTwoCTwoNaTotal{} had an invalid score in a required cell. These unavailable contrasts remain missing rather than being assigned zero.

This extension was designated descriptive before execution. Its mean primary contrast is \StageTwoCTwoReversalMeanD{} $[\StageTwoCTwoReversalLo,\StageTwoCTwoReversalHi]$ under reversal. The other three law-level intervals include zero (Table~\ref{tab:other-laws}). The reversal estimate therefore identifies a setting worth following up, but it does not convert the main study's unconfirmed primary test into a confirmed general result.

\paragraph{GRU generator and randomised signs.}
The neural extension replaces bootstrap resampling with a GRU mixture generator and compares each generated bank with a sign-ablated counterpart from the same fit and draw. In the counterpart, a generated log return $r_t$ becomes $\epsilon_t\tanh(|r_t|)$, where the signs $\epsilon_t$ are independent and equiprobable. This removes the original sign pattern while retaining a bounded function of return magnitude. Both banks undergo the same mean-shift experiment.

The plan allocated \StageTwoAPerWorld{} instances to each of three environments, or \StageTwoAInstances{} in total. Of these, \StageTwoAUnitsOk{} executed without a run failure. The last \StageTwoANotRun{} weak-signal instances were not started because the remaining wall-clock allowance was insufficient to admit another fit. In addition, \StageTwoAAOneATwoMissingCells{} required evaluation cells were invalid across \StageTwoAAOneATwoMissingUnits{} executed instances.

The frozen analysis required a valid value from every planned instance in a statement's environment. None of its five statements meets that coverage condition, so all five are \emph{not estimable}; this is different from an estimated effect whose test does not reject. Table~\ref{tab:neural-coverage} lists the available denominators. The saved descriptive comparison of zero-shift test Sharpe, original GRU bank minus sign-ablated bank, remains reportable: \StageTwoAAFourIidNullMean{} in no-signal/no-premium, \StageTwoAAFourIidPremiumMean{} in no-signal/premium, and \StageTwoAAFourWeakTimingMean{} in weak-signal/no-premium, with intervals and counts in Table~\ref{tab:neural-descriptive}. These complete-case descriptions do not replace the five unavailable confirmatory results.

\section{Retrospective Walk-Forward Evaluation on ETFs}\label{sec:etf-evaluation}

The simulation study can compare against a known market law. A real-data deployment instead asks how the selected procedures behaved over an observed market history. We evaluate twelve US-listed ETFs over 2014Q3--2025Q4: \StageThreeQuarters{} quarters, \StageThreeCells{} asset-quarter cells and \StageThreeDays{} trading days. Six searching arms and four controls are refitted or selected at quarterly boundaries. Across this deployment, \StageThreeNonfinite{} non-finite signal decisions were handled as cash targets under the frozen runtime rule. Unlike the main simulation, this experiment chooses the deploying rule by validation performance. Its primary outcome is the average across assets of the difference between the timing-score and original-score rules' chained net Sharpes.

The evaluation protocol was frozen before execution, but development had already examined the same ETFs during 2021--2025. We therefore interpret this as retrospective deployment evidence. The assets share calendar shocks, and quarterly cells are not independent replications. Uncertainty is assessed by synchronously resampling calendar-quarter blocks across the panel, using \StageThreeReplications{} bootstrap replicates. Four-quarter blocks are the main specification; two and eight quarters assess sensitivity.

Figure~\ref{fig:etf-results} shows the primary estimate and its heterogeneity. Timing minus original averages \StageThreePrimaryPoint{} Sharpe units. The 95\% intervals are $[\StageThreePrimaryLoTwo,\StageThreePrimaryHiTwo]$, $[\StageThreePrimaryLoFour,\StageThreePrimaryHiFour]$ and $[\StageThreePrimaryLoEight,\StageThreePrimaryHiEight]$ for two-, four- and eight-quarter blocks. The latter two exclude zero, while the first does not; all three contain $-\StageThreeMinimalEffect$, so a loss larger than that prespecified magnitude is not established. The difference is negative in \StageThreePrimaryNegAssets{} assets and positive in \StageThreePrimaryPosAssets{}, ranging from \StageThreePrimaryAssetMin{} for \StageThreePrimaryAssetMinName{} to \StageThreePrimaryAssetMax{} for \StageThreePrimaryAssetMaxName{}.

The six search arms all finish below buy-and-hold in every asset. Their average asset-level Sharpe deficits range from \StageThreeBHPointMin{} to \StageThreeBHPointMax{}, with bootstrap intervals below zero at all three block lengths. Differences between the five generator-search arms and direct-history GP are smaller: their absolute point estimates do not exceed \StageThreeGenRealAbsMax{}, and all corresponding intervals include zero. Thus this panel does not establish a performance gain from replacing direct-history search with a generator.

For an additional descriptive view, the equal-weight portfolio Sharpe is \StageThreePortBH{} for buy-and-hold, \StageThreePortFixed{} for the fixed rule and \StageThreePortBestSearch{} for the best observed search arm, \StageThreePortBestSearchArm{}. Portfolio Sharpe is computed from combined daily returns and differs from the primary outcome's average of asset-level Sharpes. These real-data results delimit the practical performance of the studied procedures; they do not directly replicate the simulation's mean-shift contrast or identify the true market premium.

\input{sections/extended-etf-figures.tex}
\FloatBarrier

%% file: sections/coverage-table.tex
\begin{table}[htbp]\centering
\small
\setlength{\tabcolsep}{4pt}
\renewcommand{\arraystretch}{1.18}
\caption{Coverage of the evidence reported in this paper. The middle column counts executed/planned instances, except for the ETF panel, where it counts asset-quarter cells.}\label{tab:extension-coverage}
\begin{tabular}{@{}>{\raggedright\arraybackslash}p{.25\linewidth}>{\raggedright\arraybackslash}p{.14\linewidth}>{\raggedright\arraybackslash}p{.54\linewidth}@{}}\toprule
Study & Executed /\newline planned & Available evidence\\\midrule
Main intervention & \StageOneInstances{} / \StageOneInstances{} & 29 statements: 18 confirmed, 9 not confirmed; 2 follow-ups gated off.\\
Mean-correction audit & \FitMeanTotalInstances{} / \FitMeanTotalInstances{} & Post hoc; 20 paired comparisons on the main instances.\\
Pool/bank audit & \PBTotalInstances{} / \PBTotalInstances{} & Post hoc; four selections per instance, with no run failures.\\
Fitting length (C1) & \StageTwoCOneInstances{} / \StageTwoCOneInstances{} & Ten equivalence statements; none confirmed.\\
Rule proposals (B) & \StageTwoBInstances{} / \StageTwoBInstances{} & Three tests on 15 weak-signal instances; none rejects its null.\\
Evidence transfer (B4) & \StageTwoBFourCorrInstances{} / \StageTwoBFourCorrInstances{} & Descriptive reader correction; all instance correlations restored.\\
Further laws (C2) & \StageTwoCTwoInstances{} / \StageTwoCTwoInstances{} & 124 defined contrasts; 4 invalid-score cases. Descriptive.\\
Neural generator (A) & \StageTwoAUnitsOk{} / \StageTwoAInstances{} & 48 unrun; further invalid cells. Five tests not estimable.\\
ETF deployment & \StageThreeCells{} / \StageThreeCells{} & Asset-quarter cells, not independent instances; retrospective.\\
\bottomrule\end{tabular}
\end{table}

%% file: sections/extended-etf-figures.tex
\begin{figure}[tb]\centering

\includegraphics[width=150mm]{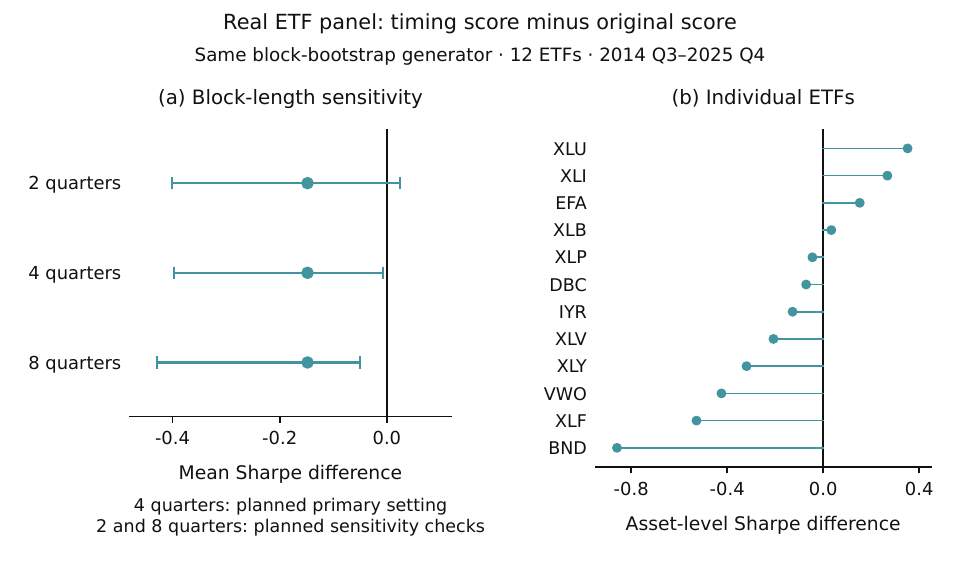}

\caption{Real-panel comparison of timing scoring and original scoring, both using the block-bootstrap generator. Left: the mean paired difference is $-0.148$; the 95\% synchronized block-bootstrap interval depends on the predeclared block length. The primary four-quarter interval excludes zero, while the two-quarter interval includes it. Right: the twelve asset-level differences are heterogeneous; these points have no asset-specific confidence intervals.}

\label{fig:etf-results}\end{figure}
\begin{figure}[tb]\centering

\includegraphics[width=150mm]{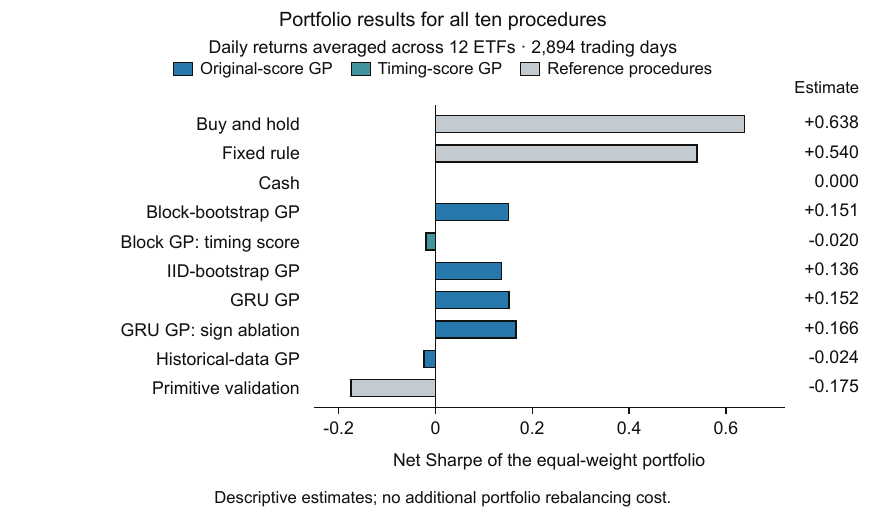}

\caption{All ten real-panel procedures, shown as equal-weight portfolio net Sharpe. Each horizontal bar extends from zero to the estimated portfolio Sharpe; the exact estimate is printed on the right. Colors identify original-score GP, timing-score GP and reference procedures; they do not indicate significance. No uncertainty intervals are shown. Buy and hold and the fixed rule have higher point estimates than every search procedure in this portfolio summary. These are descriptive estimates, with no additional portfolio-rebalancing costs.}

\label{fig:extended-etf-portfolio}\end{figure}

Two figures distinguish the mean of paired asset-level Sharpe differences (Figure~\ref{fig:etf-results}) from the Sharpe of an equal-weight portfolio return series (Figure~\ref{fig:extended-etf-portfolio}). They are different summaries and need not have the same numerical contrast.

%% file: sections/core-08.tex
\section{Implications, Limitations and Next Experiments}\label{sec:discussion}

An analyst with a fixed menu of strategies can use re-scoring to identify the best member of that menu under corrected data. An analyst evaluating a search algorithm faces a different decision. Would the algorithm have retained the same strategies if it had used corrected data from the first generation? The original shortlist alone cannot answer that question.

\paragraph{What an informative audit should report.}
A useful report separates the generator's mean from its centred fluctuations, records selected exposure alongside test performance, and explains whether a correction removes only estimated error or also an assumed market premium. It then compares the original winner, the best re-scored retained candidate, and the winner from renewed search on the same evaluation paths. Candidate retention and invalid-signal handling belong in this report: a pool of 64 survivors is not the full set of proposals the search ever visited. When computation matters, re-scoring and renewed search should be accompanied by evaluation counts and runtime; equal proposal budgets do not make the two procedures equally expensive.

\paragraph{What the present evidence does not resolve.}
The correction uses the known simulation mean. Real markets supply no such oracle, and estimating the target introduces additional uncertainty. Timing scoring changes both the payoff numerator and the volatility denominator; it is not a clean single-component ablation. The principal experiments use one bootstrap, one GP grammar, one budget, one retained-pool size and a single-asset position model. The four environments differ in more than predictability, and their instances are independent across cells. Their separate intervals are not a formal test of interaction between signal and premium. The neural extension remains incomplete under its stated analysis rule. The ETF panel reuses a market period examined during development and cannot serve as an untouched prospective test.

\paragraph{The next decisive comparisons.}
An independent replication should fix the re-scoring-versus-renewed-search comparison before examining new instances. It should vary retained-pool size while preserving all visited candidates, and compare procedures at both equal proposal budgets and measured compute budgets. A second experiment should replace the oracle with an estimated mean and vary its uncertainty; improvement under a known target need not survive target estimation. Completing the neural coverage and adding fresh market periods would address separate generalisation questions. These are proposed experiments, not results of the present study.

%% file: sections/core-09.tex
\section{Conclusion}

A rising synthetic market can favour strategies that stay invested. In the controlled study, changing the mean changed selected exposure, but the planned test did not establish a wider performance gap between the scoring rules. In the post hoc audit, re-scoring the original shortlist recovered only part of the gain from searching again in one of four environments. The other three showed no clear advantage for renewed search. To interpret a correction, readers need to know which mean was targeted, which strategies remained eligible and how much additional search was allowed.

%% file: appendix.tex
\section{Return Accounting and Execution Conventions}\label{app:accounting}

For reproduction of Sect.~\ref{sec:accounting}, log returns $r_t$ become simple returns $m_t=e^{r_t}-1$. All position variables are dimensionless. Apart from boundaries, $a_t=q_{t-1}$, $h_t=a_{t-1}$, turnover $u_t=|a_t-h_t|$, and net return $\nu_t=h_tm_t-0.0007u_t$. Non-finite evaluation signals become flagged cash targets; search candidates must pass eligibility checks. Flat accounts score zero; the variance-degeneracy threshold uses SD $10^{-12}$.

For non-degenerate returns, net Sharpe is $\sqrt{252}(\bar h\bar m+\tau-k)/s_\nu$, where $\tau$ is Eq.~\eqref{eq:decomp}'s timing term, $k$ is mean cost and $s_\nu$ is net-return SD. Subtracting executed buy-and-hold's value gives the exact relative score. Exposure remains when the strategies have different ratios of average position to volatility.

\section{The Bootstrap Weights}\label{app:weights}

For nonwrapping blocks of length $b$, starts are uniform over $M=n_S-b+1$ positions. A path of length $H=Kb+\rho$ contains $K$ full blocks and an independent $\rho$-day tail. Count each historical day's inclusions over all starts, weighting full blocks by $K$ and the tail by one; divide by $MH$ to obtain $w_j$. This implements the classical boundary-weighted block mean~\cite{kunsch1989}. Here $n_S=756$, $b=20$ and $H=252$: 737 starts, 12 full blocks and a 12-day tail.

\input{sections/derivation.tex}

\begin{figure}[htbp]\centering
\includegraphics[width=132mm]{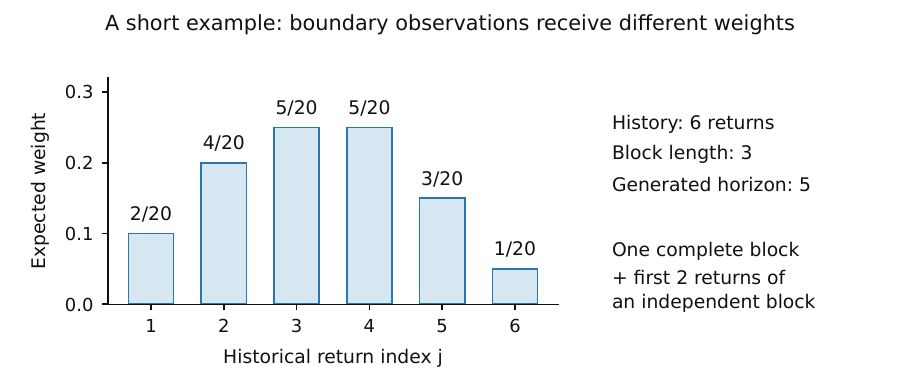}
\caption{Toy bootstrap weights for six historical days, blocks of three and a five-day output. Full and tail starts are independent. Counting each day's inclusions gives weights $(2,4,5,5,3,1)/20$; interior days receive more weight because blocks overlap.}\label{fig:blockweights}
\end{figure}

\section{World Laws and Parameter Choices}\label{app:worlds}

The market-law equations and their parameter interpretation appear in Sect.~\ref{sec:worlds}. The remaining details explain the development and sample-size choices.

Development reduced the signal range from $[0.5,0.8]$ to $[0.12,0.25]$ so timing opportunities would not overwhelm the drift effect. The other numerical constants are fixed design choices, without a documented independent calibration or sensitivity sweep.

Planning used four development instances per environment and the 80\% upper confidence bound of their paired SD. Noncentral-$t$ calculations targeted approximately 80\% power at a 0.1 effect, yielding 162, 239 and 92 for the three primary/gated comparisons. The 96 no-signal/no-premium instances were a separate resource allocation for exposure tests. These powers are marginal, not for the whole gated chain. Development instances, including repeat runs, are excluded.

\section{Search and Data Windows}\label{app:implementation}

The search in Sect.~\ref{sec:gp} uses the typed operators \texttt{where, gt, neg, add, sub, mul, safe\_div, const, lag, rolling\_mean, rolling\_std}. The controlled study selects the winner by search score. The ETF study selects by validation performance.

Auxiliary controls include direct-history and combined fitting/calibration searches, residual calibration on half the calibration year, realised-bank centring and a validation-selected primitive basis. ETF adjusted closes came from Yahoo Finance via yfinance 0.2.65 for 2008--2025: XLF, XLV, XLI, XLP, XLU, XLY, XLB, EFA, DBC, BND, VWO and IYR.

\subsection{The Search Procedure, Step by Step}\label{sec:gpsteps}

The same GP loop is used whenever a comparison calls for renewed search. Its steps explain how a generated market can change the available rules as well as their rankings:
\begin{enumerate}
\item \textbf{Prepare the scoring bank.} Fit the bootstrap to the fitting history, generate its 32 paths, and apply the arm's prescribed mean treatment if any. Choose the original or timing score before search.
\item \textbf{Propose initial rules.} Generate 128 expression-tree proposals using the six causal features and the common grammar. Apply the validity, size and depth checks, and score eligible rules on that bank.
\item \textbf{Create later candidates from promising rules.} For each of four rounds, make 480 proposals. A proposal is random with probability 0.1. Otherwise, parents are drawn uniformly from the best 64 valid searched programs; with multiple parents available, use crossover with conditional probability 0.45, and mutation otherwise. Built-in rules do not supply parents.
\item \textbf{Retain the candidates for selection.} Rank searched rules by the arm's score and keep 61, together with buy-and-hold, cash and a volatility-targeted long rule. The saved pool contains these 64 survivors, not every proposal ever visited.
\item \textbf{Choose and seal the winner.} Select the highest-scoring rule from that pool. For a fixed-pool audit, replace Steps 2--4 by re-scoring the original saved pool on the corrected bank. Neither procedure uses the known-law test outcomes to choose its winner.
\item \textbf{Evaluate the selected rule.} Run it on the instance's shared 1,024 known-law test paths and average the pathwise net Sharpes. Comparisons pair winners within each instance; the independent observations for inference are instances, not paths or proposals.
\end{enumerate}

\section{Tests and Analysis Chronology}\label{app:inference}

Let $L(d)$ be timing-score winner's test Sharpe minus original-score winner's test Sharpe when the annualised shift is $d$. The primary contrast described in Sect.~\ref{sec:intervention} is
\begin{equation}\label{eq:primary}
D=L(0)-\tfrac12\{L(+0.6)+L(-0.6)\}.
\end{equation}
The primary one-sided null $D\geq0$ is tested at 2.5\%, gating two follow-ups. Other families use Holm at 0.05 \cite{holm1979}. Exposure-response confirmation combines a mean increase above 0.3 with a positive-response share above 0.75 through an intersection--union test. The timing-score absolute-response bound is 0.1. Equivalence uses two one-sided tests within $\pm0.1$; the fitting-length extension uses a log-ratio margin of $\pm\log1.3$. Fixed-rule proportion bounds use Hoeffding \cite{hoeffding1963}, and exposure regressions use world fixed effects and HC3 standard errors \cite{mackinnon1985}. Unless explicitly indicated otherwise, reported intervals are marginal rather than simultaneous. The fixed-rule registry separately identifies its simultaneous proportion bounds.

The primary endpoint's Monte Carlo RMS error was \StageOneMcsePrimaryRms{}, versus between-instance SD \StageOneMcsePrimarySd{}. Section~\ref{sec:inference} records the analysis chronology.

\section{All Four Selections in the Correction Audit}\label{app:crossscore}

Let $Y_{pb}$ be test Sharpe of the winner from pool $p$ scored on bank $b$ (0: original; 1: corrected). Thus $Y_{00}$ is original, $Y_{01}$ re-scored, $Y_{11}$ renewed, and $Y_{10}$ the renewed pool scored on the original bank. The gap is mean $Y_{11}-Y_{01}$.

All 589 instances remain included, with \PBIidPremiumTruthInvalidTotal{} flagged cells in no-signal/premium and \PBWeakTimingTruthInvalidTotal{} in weak-signal/no-premium. Own-bank re-scoring reproduces saved winners; renewed-search improvement matches the earlier audit.

\input{sections/pool-tables.tex}
\FloatBarrier
\input{sections/primary-registry.tex}
\FloatBarrier
\input{sections/extended-tables.tex}
\FloatBarrier
\input{sections/extension-tables.tex}
\FloatBarrier

\input{sections/provenance.tex}

%% file: sections/derivation.tex
\paragraph{Counting the contribution of one historical day.}
Number fitting days from 1 to $n_S$. A legal full-block start $s$ is uniform on $1,\ldots,M$, where $M=n_S-b+1$. Historical day $j$ appears in a length-$\ell$ prefix starting at $s$ exactly when $s\leq j\leq s+\ell-1$. The number of legal starts with this property is
\begin{equation}
c_\ell(j)=\max\{0,\min(j,M)-\max(1,j-\ell+1)+1\},\qquad 1\leq\ell\leq b.
\end{equation}
Set $c_0(j)=0$. The implemented path has $K$ full blocks and one prefix of length $\rho$, so the weight in Eq.~\eqref{eq:weighted} is
\begin{equation}\label{eq:exact-weight}
w_j=\frac{Kc_b(j)+c_\rho(j)}{MH}.
\end{equation}
To verify this expression, condition on the observed fitting returns. One full block has expected sum $M^{-1}\sum_j c_b(j)m_j$, and the tail has expected sum $M^{-1}\sum_j c_\rho(j)m_j$. Sum these expectations over the $K$ blocks and tail, then divide by the path length $H$. Also $\sum_j c_b(j)=Mb$ and $\sum_j c_\rho(j)=M\rho$, so the weights sum to one. No independence assumption about the historical returns is needed for this counting argument. The draws of block starts, including the tail start, follow the implemented sampling rule.

For the six-day illustration, the full-block counts are $(1,2,3,3,2,1)$ and the two-day-prefix counts are $(1,2,2,2,1,0)$. Their sum gives $(2,4,5,5,3,1)$, divided by $4\times5=20$. The slight asymmetry comes from keeping the beginning of the final block when truncating it. This formula determines the expected generator mean; centring a finite realised bank on its own sample mean is a different transformation and is reported separately.

%% file: sections/pool-tables.tex
\subsection{Full correction-audit comparisons}\label{app:pool-tables}
Every effect below is a within-instance test-Sharpe difference. Intervals are descriptive paired 95\% Student-$t$ intervals. They are not adjusted simultaneous intervals.
\begin{longtable}{@{}p{36mm}p{48mm}rrr@{}}
\caption{All saved contrasts in the crossed pool--bank comparison.}\label{tab:pool-effects}\\\toprule
Environment & Difference & Mean & 95\% interval & SD\\\midrule
\endfirsthead\toprule
Environment & Difference & Mean & 95\% interval & SD\\\midrule
\endhead
No signal, no premium & Re-score minus original & $\PBIidNullDeltaFixedMean$ & $[\PBIidNullDeltaFixedLo,\PBIidNullDeltaFixedHi]$ & $\PBIidNullDeltaFixedSd$\\
 & Renewed minus original & $\PBIidNullDeltaFullMean$ & $[\PBIidNullDeltaFullLo,\PBIidNullDeltaFullHi]$ & $\PBIidNullDeltaFullSd$\\
 & Renewed minus re-score & $\PBIidNullRMean$ & $[\PBIidNullRLo,\PBIidNullRHi]$ & $\PBIidNullRSd$\\
 & New pool: corrected minus original bank & $\PBIidNullCtxMean$ & $[\PBIidNullCtxLo,\PBIidNullCtxHi]$ & $\PBIidNullCtxSd$\\
\addlinespace
No signal, premium & Re-score minus original & $\PBIidPremiumDeltaFixedMean$ & $[\PBIidPremiumDeltaFixedLo,\PBIidPremiumDeltaFixedHi]$ & $\PBIidPremiumDeltaFixedSd$\\
 & Renewed minus original & $\PBIidPremiumDeltaFullMean$ & $[\PBIidPremiumDeltaFullLo,\PBIidPremiumDeltaFullHi]$ & $\PBIidPremiumDeltaFullSd$\\
 & Renewed minus re-score & $\PBIidPremiumRMean$ & $[\PBIidPremiumRLo,\PBIidPremiumRHi]$ & $\PBIidPremiumRSd$\\
 & New pool: corrected minus original bank & $\PBIidPremiumCtxMean$ & $[\PBIidPremiumCtxLo,\PBIidPremiumCtxHi]$ & $\PBIidPremiumCtxSd$\\
\addlinespace
Weak signal, no premium & Re-score minus original & $\PBWeakTimingDeltaFixedMean$ & $[\PBWeakTimingDeltaFixedLo,\PBWeakTimingDeltaFixedHi]$ & $\PBWeakTimingDeltaFixedSd$\\
 & Renewed minus original & $\PBWeakTimingDeltaFullMean$ & $[\PBWeakTimingDeltaFullLo,\PBWeakTimingDeltaFullHi]$ & $\PBWeakTimingDeltaFullSd$\\
 & Renewed minus re-score & $\PBWeakTimingRMean$ & $[\PBWeakTimingRLo,\PBWeakTimingRHi]$ & $\PBWeakTimingRSd$\\
 & New pool: corrected minus original bank & $\PBWeakTimingCtxMean$ & $[\PBWeakTimingCtxLo,\PBWeakTimingCtxHi]$ & $\PBWeakTimingCtxSd$\\
\addlinespace
Weak signal, premium & Re-score minus original & $\PBWeakTimingPremiumDeltaFixedMean$ & $[\PBWeakTimingPremiumDeltaFixedLo,\PBWeakTimingPremiumDeltaFixedHi]$ & $\PBWeakTimingPremiumDeltaFixedSd$\\
 & Renewed minus original & $\PBWeakTimingPremiumDeltaFullMean$ & $[\PBWeakTimingPremiumDeltaFullLo,\PBWeakTimingPremiumDeltaFullHi]$ & $\PBWeakTimingPremiumDeltaFullSd$\\
 & Renewed minus re-score & $\PBWeakTimingPremiumRMean$ & $[\PBWeakTimingPremiumRLo,\PBWeakTimingPremiumRHi]$ & $\PBWeakTimingPremiumRSd$\\
 & New pool: corrected minus original bank & $\PBWeakTimingPremiumCtxMean$ & $[\PBWeakTimingPremiumCtxLo,\PBWeakTimingPremiumCtxHi]$ & $\PBWeakTimingPremiumCtxSd$\\
\addlinespace
\bottomrule\end{longtable}
\begin{table}[htbp]\centering\small
\caption{Dispersion of absolute levels and winner stability. Parentheses contain across-instance SD. The final two columns count identical winners after changing only the scoring bank, in the original and renewed pools respectively.}\label{tab:pool-stability}
\begin{tabularx}{\linewidth}{@{}Xrrrrrr@{}}\toprule
Environment & Original & Re-score & Renewed & \shortstack{New pool,\\old bank} & \shortstack{Same\\old pool} & \shortstack{Same\\new pool}\\\midrule
No signal, no premium & \shortstack{$\PBIidNullYZeroZeroMean$\\$(\PBIidNullYZeroZeroSd)$} & \shortstack{$\PBIidNullYZeroOneMean$\\$(\PBIidNullYZeroOneSd)$} & \shortstack{$\PBIidNullYOneOneMean$\\$(\PBIidNullYOneOneSd)$} & \shortstack{$\PBIidNullYOneZeroMean$\\$(\PBIidNullYOneZeroSd)$} & \PBIidNullSameAA/\PBIidNullN & \PBIidNullSameBB/\PBIidNullN\\
No signal, premium & \shortstack{$\PBIidPremiumYZeroZeroMean$\\$(\PBIidPremiumYZeroZeroSd)$} & \shortstack{$\PBIidPremiumYZeroOneMean$\\$(\PBIidPremiumYZeroOneSd)$} & \shortstack{$\PBIidPremiumYOneOneMean$\\$(\PBIidPremiumYOneOneSd)$} & \shortstack{$\PBIidPremiumYOneZeroMean$\\$(\PBIidPremiumYOneZeroSd)$} & \PBIidPremiumSameAA/\PBIidPremiumN & \PBIidPremiumSameBB/\PBIidPremiumN\\
Weak signal, no premium & \shortstack{$\PBWeakTimingYZeroZeroMean$\\$(\PBWeakTimingYZeroZeroSd)$} & \shortstack{$\PBWeakTimingYZeroOneMean$\\$(\PBWeakTimingYZeroOneSd)$} & \shortstack{$\PBWeakTimingYOneOneMean$\\$(\PBWeakTimingYOneOneSd)$} & \shortstack{$\PBWeakTimingYOneZeroMean$\\$(\PBWeakTimingYOneZeroSd)$} & \PBWeakTimingSameAA/\PBWeakTimingN & \PBWeakTimingSameBB/\PBWeakTimingN\\
Weak signal, premium & \shortstack{$\PBWeakTimingPremiumYZeroZeroMean$\\$(\PBWeakTimingPremiumYZeroZeroSd)$} & \shortstack{$\PBWeakTimingPremiumYZeroOneMean$\\$(\PBWeakTimingPremiumYZeroOneSd)$} & \shortstack{$\PBWeakTimingPremiumYOneOneMean$\\$(\PBWeakTimingPremiumYOneOneSd)$} & \shortstack{$\PBWeakTimingPremiumYOneZeroMean$\\$(\PBWeakTimingPremiumYOneZeroSd)$} & \PBWeakTimingPremiumSameAA/\PBWeakTimingPremiumN & \PBWeakTimingPremiumSameBB/\PBWeakTimingPremiumN\\
\bottomrule\end{tabularx}\end{table}

%% file: sections/primary-registry.tex
\section{Complete Registry of the Frozen Stage 1 Statements}\label{app:primaryregistry}\label{app:additional}

This registry reports every frozen statement, including unconfirmed statements and gated comparisons that were not tested. Values are copied from the accepted analysis record, rather than recomputed from the paper's rounded numbers. The independent unit is the market instance. ``Confirmed'' means the frozen null was rejected in its specified direction or equivalence test; ``not confirmed'' does not establish the opposite claim. The three chain members use a fixed-order 2.5\% procedure. The other families use Holm adjustment within each family at 5\%. Reported intervals are marginal, not simultaneous decision intervals, except where explicitly stated.

The saved analysis contains 29 statements: 18 confirmed, 9 not confirmed and 2 behind closed gates. For the closed gates we give descriptive estimates and the recorded intervals, but omit their numerical $p$-values because the planned testing gate was not opened. G2's 97.5\% interval is the planned two-sided decision interval; its 95\% interval is descriptive only.

\begin{table}[htbp]\centering\small
\setlength{\tabcolsep}{4pt}\renewcommand{\arraystretch}{1.15}
\caption{The fixed-order primary testing chain.}\label{tab:registrychain}
\begin{tabular}{@{}>{\raggedright\arraybackslash}p{0.10\textwidth}>{\raggedright\arraybackslash}p{0.40\textwidth}>{\raggedright\arraybackslash}p{0.32\textwidth}>{\raggedright\arraybackslash}p{0.12\textwidth}@{}}
\toprule
ID & Question, threshold and sample & Recorded estimate and uncertainty & Status \\
\midrule

Primary & Weak signal, no premium; $n=162$.\par Baseline-adjusted additional harm: $D<0$. A loss exceeding 0.1 additionally requires the upper 95\% limit below $-0.1$. & $-0.0238$\par 95\% $[-0.0780, +0.0304]$\par One-sided $p$ $0.1940$ & Not confirmed \\ \addlinespace[4pt]
G1 & No signal, premium; $n=239$.\par At zero shift, timing-score minus original-score test Sharpe $<0$. Opens only after the primary test. & $-0.4237$\par 95\% $[-0.4808, -0.3666]$\par No formal test & Gate closed; not tested \\ \addlinespace[4pt]
G2 & Weak signal, premium; $n=92$.\par Average timing-minus-original test Sharpe across the two nonzero shifts differs from zero. Opens after G1; total two-sided level 2.5\%. & $-0.0395$\par 95\% descriptive $[-0.1067, +0.0276]$\par 97.5\% planned $[-0.1165, +0.0375]$\par No formal test & Gate closed; not tested \\ \addlinespace[4pt]
\bottomrule\end{tabular}
\end{table}
\FloatBarrier

\paragraph{Fixed-rule slope checks (P1).}
Each instance evaluates the same fifteen rule specifications at the three mean shifts. A fixed rule can still change its positions when its input prices change. For each rule, a three-point linear fit gives the score's slope against the shift. The original-score slope is compared with the unshifted median pathwise coefficient $\bar h s_m/s_{\nu}-1$, where $s_m$ and $s_{\nu}$ are market and net-strategy return standard deviations. Flat strategies use the implementation's coefficient $-1$. This is an empirical approximation check, not a theorem about adaptive selection. Each P1 row first defines a criterion within an instance; its count is the number of instances meeting that criterion. The outer test asks whether this share exceeds 75\%. The reported Hoeffding lower bounds are simultaneous across the four P1 shares; the recorded $p$-values use conservative Chernoff bounds followed by Holm adjustment.

\begingroup\small
\setlength{\tabcolsep}{4pt}\renewcommand{\arraystretch}{1.15}
\begin{longtable}{@{}>{\raggedright\arraybackslash}p{0.10\textwidth}>{\raggedright\arraybackslash}p{0.40\textwidth}>{\raggedright\arraybackslash}p{0.32\textwidth}>{\raggedright\arraybackslash}p{0.12\textwidth}@{}}
\caption{Fixed-rule score responses (P1).}\label{tab:registryp1}\\
\toprule
ID & Question, threshold and sample & Recorded estimate and uncertainty & Status \\
\midrule\endfirsthead
\multicolumn{4}{l}{Continued from previous page}\\\toprule
ID & Question, threshold and sample & Recorded estimate and uncertainty & Status \\
\midrule\endhead
\midrule\multicolumn{4}{r}{Continued on next page}\\\endfoot
\bottomrule\endlastfoot
P1a & All four environments; $n=589$.\par Across the 15 fixed rules, median absolute slope--coefficient error $<0.1$. More than 75\% of instances should meet this criterion. & 490/589 (83.2\%)\par 95\% simultaneous lower bound $0.7709$\par Holm $p$ $2.05\times10^{-5}$ & Confirmed \\ \addlinespace[4pt]
P1b & All four environments; $n=589$.\par At least 75\% of the 15 rules have absolute slope--coefficient error $<0.1$. More than 75\% of instances should meet this criterion. & 80/589 (13.6\%)\par 95\% simultaneous lower bound $0.0748$\par Holm $p$ $1.0000$ & Not confirmed \\ \addlinespace[4pt]
P1c & All four environments; $n=589$.\par Median absolute timing-score slope across the 15 rules $<0.05$. More than 75\% of instances should meet this criterion. & 589/589 (100.0\%)\par 95\% simultaneous lower bound $0.9390$\par Holm $p$ $1.03\times10^{-73}$ & Confirmed \\ \addlinespace[4pt]
P1d & All four environments; $n=589$.\par At least 90\% of the 15 rules have absolute timing-score slope $<0.1$. More than 75\% of instances should meet this criterion. & 552/589 (93.7\%)\par 95\% simultaneous lower bound $0.8762$\par Holm $p$ $1.81\times10^{-31}$ & Confirmed \\ \addlinespace[4pt]
\end{longtable}\endgroup

\begingroup\small
\setlength{\tabcolsep}{4pt}\renewcommand{\arraystretch}{1.15}
\begin{longtable}{@{}>{\raggedright\arraybackslash}p{0.10\textwidth}>{\raggedright\arraybackslash}p{0.40\textwidth}>{\raggedright\arraybackslash}p{0.32\textwidth}>{\raggedright\arraybackslash}p{0.12\textwidth}@{}}
\caption{Selected exposure and test performance (P2--P3).}\label{tab:registryp23}\\
\toprule
ID & Question, threshold and sample & Recorded estimate and uncertainty & Status \\
\midrule\endfirsthead
\multicolumn{4}{l}{Continued from previous page}\\\toprule
ID & Question, threshold and sample & Recorded estimate and uncertainty & Status \\
\midrule\endhead
\midrule\multicolumn{4}{r}{Continued on next page}\\\endfoot
\bottomrule\endlastfoot
P2a & No signal, no premium; $n=96$.\par Original-score selected exposure, upward minus downward shift: mean $>0.3$ and positive-response share $>0.75$. & $+0.6302$\par 95\% $[+0.5599, +0.7004]$\par 95.8\% positive\par Holm $p$ $1.90\times10^{-7}$ & Confirmed \\ \addlinespace[4pt]
P2c & No signal, no premium; $n=96$.\par Timing-score selected exposure: mean absolute upward-minus-downward change $<0.1$. & $+0.1886$\par 95\% $[+0.1487, +0.2286]$\par Holm $p$ $1.0000$ & Not confirmed \\ \addlinespace[4pt]
P2a & No signal, premium; $n=239$.\par Original-score selected exposure, upward minus downward shift: mean $>0.3$ and positive-response share $>0.75$. & $+0.5416$\par 95\% $[+0.4990, +0.5841]$\par 95.0\% positive\par Holm $p$ $8.41\times10^{-16}$ & Confirmed \\ \addlinespace[4pt]
P2c & No signal, premium; $n=239$.\par Timing-score selected exposure: mean absolute upward-minus-downward change $<0.1$. & $+0.2204$\par 95\% $[+0.1946, +0.2462]$\par Holm $p$ $1.0000$ & Not confirmed \\ \addlinespace[4pt]
P2e & No signal, no premium; $n=96$.\par Original-score test Sharpe, upward minus downward shift: equivalence within $\pm0.1$. & $+0.0190$\par 90\% $[-0.0222, +0.0602]$\par Holm $p$ $0.0023$ & Confirmed \\ \addlinespace[4pt]
P2f & No signal, premium; $n=239$.\par Original-score test Sharpe, upward minus downward shift: mean $>0$. & $+0.5926$\par 95\% $[+0.5421, +0.6431]$\par Holm $p$ $2.73\times10^{-62}$ & Confirmed \\ \addlinespace[4pt]
P3a & Weak signal, no premium; $n=162$.\par Timing-minus-original test Sharpe at zero shift: equivalence within $\pm0.1$. & $+0.0722$\par 90\% $[+0.0251, +0.1193]$\par Holm $p$ $0.1653$ & Not confirmed \\ \addlinespace[4pt]
P3b & Weak signal, no premium; $n=162$.\par Timing-minus-original test Sharpe at upward shift: mean $>0$. & $+0.0699$\par 95\% $[+0.0091, +0.1308]$\par Holm $p$ $0.0246$ & Confirmed \\ \addlinespace[4pt]
P3c & Weak signal, no premium; $n=162$.\par Timing-minus-original test Sharpe at downward shift: mean $>0$. & $+0.1220$\par 95\% $[+0.0576, +0.1864]$\par Holm $p$ $0.0004$ & Confirmed \\ \addlinespace[4pt]
\end{longtable}\endgroup

\begingroup\small
\setlength{\tabcolsep}{4pt}\renewcommand{\arraystretch}{1.15}
\begin{longtable}{@{}>{\raggedright\arraybackslash}p{0.10\textwidth}>{\raggedright\arraybackslash}p{0.40\textwidth}>{\raggedright\arraybackslash}p{0.32\textwidth}>{\raggedright\arraybackslash}p{0.12\textwidth}@{}}
\caption{Timing-component preservation and loss (P4).}\label{tab:registryp4}\\
\toprule
ID & Question, threshold and sample & Recorded estimate and uncertainty & Status \\
\midrule\endfirsthead
\multicolumn{4}{l}{Continued from previous page}\\\toprule
ID & Question, threshold and sample & Recorded estimate and uncertainty & Status \\
\midrule\endhead
\midrule\multicolumn{4}{r}{Continued on next page}\\\endfoot
\bottomrule\endlastfoot
P4 NI & Weak signal, no premium; $n=162$.\par Timing component of the timing-score winner at shift $-0.6$, minus that of original search at zero shift: $>-0.1$ (non-inferiority). & $+0.2146$\par 95\% $[+0.1640, +0.2652]$\par Holm $p$ $3.15\times10^{-24}$ & Confirmed \\ \addlinespace[4pt]
P4 NI & Weak signal, no premium; $n=162$.\par Timing component of the timing-score winner at shift $+0.0$, minus that of original search at zero shift: $>-0.1$ (non-inferiority). & $+0.2097$\par 95\% $[+0.1606, +0.2588]$\par Holm $p$ $1.10\times10^{-24}$ & Confirmed \\ \addlinespace[4pt]
P4 NI & Weak signal, no premium; $n=162$.\par Timing component of the timing-score winner at shift $+0.6$, minus that of original search at zero shift: $>-0.1$ (non-inferiority). & $+0.2044$\par 95\% $[+0.1542, +0.2547]$\par Holm $p$ $2.11\times10^{-23}$ & Confirmed \\ \addlinespace[4pt]
P4 loss & Weak signal, no premium; $n=162$.\par Timing component of the original-score winner at shift $-0.6$, minus its zero-shift counterpart: $<-0.1$ (loss larger than the margin). & $-0.0420$\par 95\% $[-0.0860, +0.0021]$\par Holm $p$ $1.0000$ & Not confirmed \\ \addlinespace[4pt]
P4 loss & Weak signal, no premium; $n=162$.\par Timing component of the original-score winner at shift $+0.6$, minus its zero-shift counterpart: $<-0.1$ (loss larger than the margin). & $+0.0046$\par 95\% $[-0.0411, +0.0503]$\par Holm $p$ $1.0000$ & Not confirmed \\ \addlinespace[4pt]
P4 NI & Weak signal, premium; $n=92$.\par Timing component of the timing-score winner at shift $-0.6$, minus that of original search at zero shift: $>-0.1$ (non-inferiority). & $+0.2073$\par 95\% $[+0.1421, +0.2726]$\par Holm $p$ $1.69\times10^{-14}$ & Confirmed \\ \addlinespace[4pt]
P4 NI & Weak signal, premium; $n=92$.\par Timing component of the timing-score winner at shift $+0.0$, minus that of original search at zero shift: $>-0.1$ (non-inferiority). & $+0.2220$\par 95\% $[+0.1574, +0.2865]$\par Holm $p$ $1.42\times10^{-15}$ & Confirmed \\ \addlinespace[4pt]
P4 NI & Weak signal, premium; $n=92$.\par Timing component of the timing-score winner at shift $+0.6$, minus that of original search at zero shift: $>-0.1$ (non-inferiority). & $+0.1865$\par 95\% $[+0.1239, +0.2492]$\par Holm $p$ $5.24\times10^{-14}$ & Confirmed \\ \addlinespace[4pt]
P4 loss & Weak signal, premium; $n=92$.\par Timing component of the original-score winner at shift $-0.6$, minus its zero-shift counterpart: $<-0.1$ (loss larger than the margin). & $-0.0463$\par 95\% $[-0.1036, +0.0110]$\par Holm $p$ $1.0000$ & Not confirmed \\ \addlinespace[4pt]
P4 loss & Weak signal, premium; $n=92$.\par Timing component of the original-score winner at shift $+0.6$, minus its zero-shift counterpart: $<-0.1$ (loss larger than the margin). & $-0.0647$\par 95\% $[-0.1184, -0.0109]$\par Holm $p$ $1.0000$ & Not confirmed \\ \addlinespace[4pt]
\end{longtable}\endgroup

\begingroup\small
\setlength{\tabcolsep}{4pt}\renewcommand{\arraystretch}{1.15}
\begin{longtable}{@{}>{\raggedright\arraybackslash}p{0.10\textwidth}>{\raggedright\arraybackslash}p{0.40\textwidth}>{\raggedright\arraybackslash}p{0.32\textwidth}>{\raggedright\arraybackslash}p{0.12\textwidth}@{}}
\caption{Associations with fitted-mean error (P5).}\label{tab:registryp5}\\
\toprule
ID & Question, threshold and sample & Recorded estimate and uncertainty & Status \\
\midrule\endfirsthead
\multicolumn{4}{l}{Continued from previous page}\\\toprule
ID & Question, threshold and sample & Recorded estimate and uncertainty & Status \\
\midrule\endhead
\midrule\multicolumn{4}{r}{Continued on next page}\\\endfoot
\bottomrule\endlastfoot
P5a & All four environments; $n=589$.\par Original-score selected exposure versus fitted-mean error: regression slope $>0$. & Slope $+0.4115$\par HC3 SE $0.0169$\par Holm $p$ $2.00\times10^{-90}$ & Confirmed \\ \addlinespace[4pt]
P5b & All four environments; $n=589$.\par Timing-score selected exposure versus fitted-mean error: regression slope equivalent within $\pm0.1$. & Slope $+0.0152$\par HC3 SE $0.0156$\par Holm $p$ $7.45\times10^{-8}$ & Confirmed \\ \addlinespace[4pt]
P5c & All four environments; $n=589$.\par Within-world rank association between absolute fitted-mean error and oracle-minus-original test Sharpe; a one-sided permutation test asks for positive association under within-world exchangeability. & Rank statistic $+0.1154$\par Holm $p$ $0.0024$ & Confirmed \\ \addlinespace[4pt]
\end{longtable}\endgroup

\paragraph{Timing-component tests and fitted-mean associations.}
The P4 endpoint is the evaluated timing component after costs, divided by market risk and averaged over test paths; it is not total test Sharpe. Its comparisons require a positive mean timing component for original search at zero shift in the relevant world, a condition satisfied in both weak-signal environments in the saved analysis. Non-inferiority asks whether a loss larger than 0.1 can be excluded. The separate loss tests ask for evidence of a decrease larger than 0.1; an interval below zero alone is not enough.

P5 uses unshifted searches. Fitted-mean error is $\sqrt{252}(\mu_G-\mu_\star)/s_{\rm bank}$, using the unshifted bank's pooled standard deviation. The two regressions include world fixed effects and HC3 standard errors, with the recorded working $t$ reference. P5c ranks observations within each world and permutes the oracle-reference gap within worlds (10,000 permutations), using the upper tail for the pre-specified positive direction. The oracle gap can be negative; it is a difference between two finite searches, not regret from a known optimal strategy. These are observational associations across instances.

\paragraph{Provenance.}
This registry preserves the endpoint definitions, sample sizes, thresholds, decisions and uncertainty levels of the archived analysis (SHA-256 prefix \texttt{f47b3010b8ab}). Values are rounded for display.

%% file: sections/extended-tables.tex
\section{Additional Treatment and ETF Results}
\subsection{Complete mean-treatment comparisons}

Table~\ref{tab:extended-mean-treatments} reports all five alternatives in each environment. The intervals are marginal, paired 95\% Student-$t$ intervals over the independent simulation instances; they are not adjusted for selecting among these 20 comparisons. Every row uses original scoring on the unmodified generator as its reference. ``Bank-mean correction'' removes the realised error of the finite scoring bank relative to the known market mean, whereas ``fit-mean correction'' removes the generator's expected mean error. These are distinct oracle interventions.

\begin{table}[tb]\centering\small

\caption{All mean-treatment effects on test Sharpe.}

\label{tab:extended-mean-treatments}

\setlength{\tabcolsep}{5pt}\begin{tabular}{llrr}\toprule

Environment & Alternative & Mean & 95\% interval \\ \midrule

No signal / no premium & Timing score & $-0.133$ & $[-0.175, -0.090]$ \\

 & Half mean removed & $-0.062$ & $[-0.114, -0.011]$ \\

 & All mean removed & $-0.034$ & $[-0.079, +0.010]$ \\

 & Fit-mean correction & $-0.034$ & $[-0.079, +0.010]$ \\

 & Bank-mean correction & $-0.043$ & $[-0.098, +0.011]$ \\

\addlinespace

No signal / premium & Timing score & $-0.424$ & $[-0.481, -0.367]$ \\

 & Half mean removed & $-0.172$ & $[-0.215, -0.129]$ \\

 & All mean removed & $-0.414$ & $[-0.474, -0.354]$ \\

 & Fit-mean correction & $+0.049$ & $[-0.007, +0.106]$ \\

 & Bank-mean correction & $+0.121$ & $[+0.061, +0.181]$ \\

\addlinespace

Weak signal / no premium & Timing score & $+0.072$ & $[+0.016, +0.128]$ \\

 & Half mean removed & $+0.060$ & $[+0.013, +0.108]$ \\

 & All mean removed & $+0.114$ & $[+0.060, +0.168]$ \\

 & Fit-mean correction & $+0.114$ & $[+0.060, +0.168]$ \\

 & Bank-mean correction & $+0.105$ & $[+0.051, +0.158]$ \\

\addlinespace

Weak signal / premium & Timing score & $-0.078$ & $[-0.159, +0.004]$ \\

 & Half mean removed & $-0.037$ & $[-0.106, +0.033]$ \\

 & All mean removed & $-0.149$ & $[-0.232, -0.067]$ \\

 & Fit-mean correction & $+0.034$ & $[-0.040, +0.108]$ \\

 & Bank-mean correction & $+0.067$ & $[-0.008, +0.142]$ \\

\bottomrule\end{tabular}\end{table}

\input{sections/extended-fitmean-figure.tex}
\FloatBarrier
\subsection{Complete real-panel Sharpe values}

Table~\ref{tab:extended-etf-values} reports the chained daily net-return Sharpe for every asset and procedure. Bold marks the highest point estimate within each asset; it does not denote a significant difference. The portfolio row is the Sharpe of the daily equal-weight return series, not the average of asset-level Sharpe ratios. No additional equal-weight portfolio rebalancing cost is charged.

\begin{table}[!htbp]\centering\footnotesize

\caption{All asset-level and portfolio Sharpe estimates.}

\label{tab:extended-etf-values}\setlength{\tabcolsep}{3.2pt}

\begin{tabular}{lrrrrrrrrrr}\toprule

Asset & BGP & TGP & IGP & GGP & GSG & RGP & PV & BH & Cash & Fixed \\ \midrule

XLF & 0.396 & -0.132 & 0.397 & 0.176 & 0.265 & -0.276 & -0.027 & \textbf{0.630} & 0.000 & 0.498 \\

XLV & 0.078 & -0.129 & 0.091 & 0.111 & 0.233 & -0.183 & -0.166 & \textbf{0.661} & 0.000 & 0.638 \\

XLI & 0.143 & 0.410 & 0.117 & 0.217 & 0.246 & 0.299 & -0.240 & \textbf{0.662} & 0.000 & 0.497 \\

XLP & 0.255 & 0.210 & 0.248 & 0.348 & 0.081 & 0.481 & 0.089 & \textbf{0.590} & 0.000 & 0.506 \\

XLU & -0.165 & 0.187 & 0.474 & 0.262 & 0.243 & 0.141 & 0.156 & \textbf{0.575} & 0.000 & 0.538 \\

XLY & 0.229 & -0.090 & 0.183 & -0.074 & 0.252 & 0.139 & -0.224 & 0.678 & 0.000 & \textbf{0.722} \\

XLB & -0.096 & -0.062 & -0.206 & 0.084 & 0.138 & -0.026 & -0.182 & \textbf{0.458} & 0.000 & 0.181 \\

EFA & -0.007 & 0.145 & 0.148 & 0.248 & 0.115 & 0.144 & -0.097 & \textbf{0.425} & 0.000 & 0.170 \\

DBC & -0.079 & -0.151 & -0.147 & -0.287 & -0.448 & -0.494 & -0.004 & \textbf{0.086} & 0.000 & -0.021 \\

BND & 0.163 & -0.696 & -0.514 & -0.246 & 0.036 & 0.104 & 0.002 & \textbf{0.401} & 0.000 & 0.360 \\

VWO & 0.279 & -0.145 & -0.070 & 0.285 & -0.006 & -0.342 & -0.296 & \textbf{0.343} & 0.000 & 0.217 \\

IYR & 0.015 & -0.112 & 0.050 & -0.010 & -0.165 & 0.242 & -0.107 & \textbf{0.377} & 0.000 & 0.322 \\

\midrule

Portfolio & 0.151 & -0.020 & 0.136 & 0.152 & 0.166 & -0.024 & -0.175 & \textbf{0.638} & 0.000 & 0.540 \\

\bottomrule\end{tabular}

\vspace{4pt}\parbox{\linewidth}{\footnotesize BGP: block-bootstrap GP; TGP: block GP with timing scoring; IGP: IID-bootstrap GP; GGP: GRU GP; GSG: GRU GP with sign ablation; RGP: historical-data GP; PV: primitive-rule validation; BH: buy and hold; Cash: cash; Fixed: fixed rule.}

\end{table}

%% file: sections/extended-fitmean-figure.tex
\begin{figure}[htbp]\centering

\includegraphics[width=150mm]{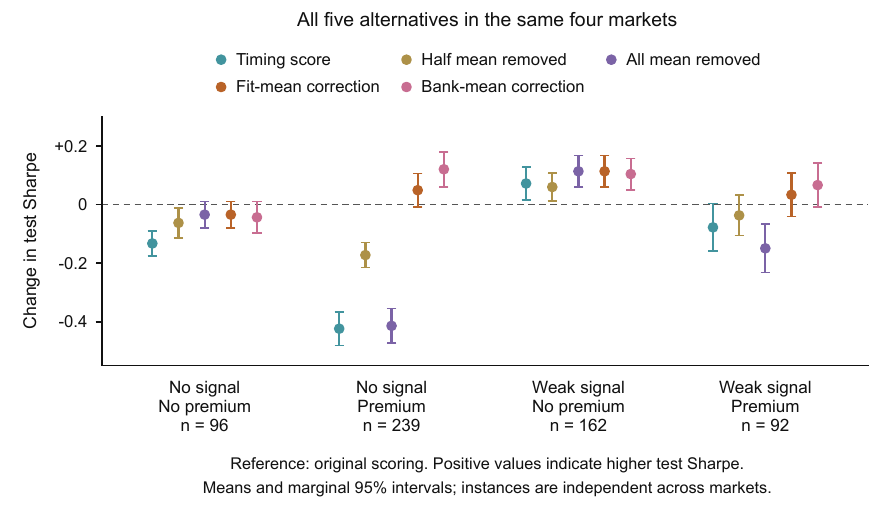}

\caption{Complete treatment comparison on shared axes. Within each of four independent environments, five colored estimates show paired mean changes in known-law test Sharpe relative to original scoring; whiskers are marginal 95\% intervals. Treatment colors are consistent with Figure~\ref{fig:meancorrection}. Fit-mean correction is the intervention used in the re-scoring audit. Horizontal offsets separate treatments, without implying paired instances or an interaction test across environments.}

\label{fig:extended-means}\end{figure}

%% file: sections/extension-tables.tex
\section{Complete Extension Results}\label{app:extension-results}

The tables retain all prespecified comparisons and the saved descriptive outputs. Intervals are marginal, not simultaneous. Test decisions follow the corresponding frozen analysis; an interval containing zero is not an equivalence result. Archive codes identify sources and are not additional experimental factors. Counts for correction audits reuse the main instances and must not be added to the main sample size.

\subsection{Fitting-History Length}\label{app:length-definition}
On each unshifted search path $j$, let $\bar h_{\pi,j}$ be the selected strategy's mean position and $s_{\nu,\pi,j}$ its net-return standard deviation. Use the same definitions for buy-and-hold ($\BH$), including execution delays and costs. The contribution of the market mean to their Sharpe difference is
\[
  \sqrt{252}\,\bar m_j \left(
  \frac{\bar h_{\pi,j}}{s_{\nu,\pi,j}} -
  \frac{\bar h_{\BH,j}}{s_{\nu,\BH,j}}
  \right).
\]
A flat account contributes zero to its own term. We average these contributions across search paths for each winner. This diagnostic uses a mean even though selection uses the median score.

The dispersion ratio compares the original-score winner's market-mean score component at the stated length with its 252-day value, after dividing by $\sqrt{252/n_S}$. Its target is one and the equivalence band is $[1/1.3,1.3]$. The second quantity is the mean of the same component for the timing-score winner, with equivalence margin $\pm0.1$. Each environment contains 64 paired instances across lengths. Ratio intervals use 2,000 instance-bootstrap resamples; mean intervals use the saved $t$ calculation. Both sets below are 95\% display intervals; the ten decisions come from the frozen equivalence tests after Holm adjustment.

\begin{table}[htbp]\centering
\small
\setlength{\tabcolsep}{4pt}
\renewcommand{\arraystretch}{1.18}
\caption{All ten fitting-length comparisons (record C1). Both environments have zero market premium. All ten equivalence statements are not confirmed.}\label{tab:history-length-results}
\begin{tabular}{@{}p{.23\linewidth}p{.14\linewidth}r r l r@{}}\toprule
Quantity & Environment & Days & Estimate & 95\% interval & Holm $p$\\\midrule
Dispersion ratio & No signal & 63 & $\StageTwoCOneRIidNullSixtyThreeRatio$ & $[\StageTwoCOneRIidNullSixtyThreeLo,\StageTwoCOneRIidNullSixtyThreeHi]$ & $\StageTwoCOneRIidNullSixtyThreePHolm$\\
Dispersion ratio & No signal & 756 & $\StageTwoCOneRIidNullSevenFiftySixRatio$ & $[\StageTwoCOneRIidNullSevenFiftySixLo,\StageTwoCOneRIidNullSevenFiftySixHi]$ & $\StageTwoCOneRIidNullSevenFiftySixPHolm$\\
Dispersion ratio & Weak signal & 63 & $\StageTwoCOneRWeakTimingSixtyThreeRatio$ & $[\StageTwoCOneRWeakTimingSixtyThreeLo,\StageTwoCOneRWeakTimingSixtyThreeHi]$ & $\StageTwoCOneRWeakTimingSixtyThreePHolm$\\
Dispersion ratio & Weak signal & 756 & $\StageTwoCOneRWeakTimingSevenFiftySixRatio$ & $[\StageTwoCOneRWeakTimingSevenFiftySixLo,\StageTwoCOneRWeakTimingSevenFiftySixHi]$ & $\StageTwoCOneRWeakTimingSevenFiftySixPHolm$\\
Timing-winner mean & No signal & 63 & $\StageTwoCOneTIidNullSixtyThreeMean$ & $[\StageTwoCOneTIidNullSixtyThreeLo,\StageTwoCOneTIidNullSixtyThreeHi]$ & $\StageTwoCOneTIidNullSixtyThreePHolm$\\
Timing-winner mean & No signal & 252 & $\StageTwoCOneTIidNullTwoFiftyTwoMean$ & $[\StageTwoCOneTIidNullTwoFiftyTwoLo,\StageTwoCOneTIidNullTwoFiftyTwoHi]$ & $\StageTwoCOneTIidNullTwoFiftyTwoPHolm$\\
Timing-winner mean & No signal & 756 & $\StageTwoCOneTIidNullSevenFiftySixMean$ & $[\StageTwoCOneTIidNullSevenFiftySixLo,\StageTwoCOneTIidNullSevenFiftySixHi]$ & $\StageTwoCOneTIidNullSevenFiftySixPHolm$\\
Timing-winner mean & Weak signal & 63 & $\StageTwoCOneTWeakTimingSixtyThreeMean$ & $[\StageTwoCOneTWeakTimingSixtyThreeLo,\StageTwoCOneTWeakTimingSixtyThreeHi]$ & $\StageTwoCOneTWeakTimingSixtyThreePHolm$\\
Timing-winner mean & Weak signal & 252 & $\StageTwoCOneTWeakTimingTwoFiftyTwoMean$ & $[\StageTwoCOneTWeakTimingTwoFiftyTwoLo,\StageTwoCOneTWeakTimingTwoFiftyTwoHi]$ & $\StageTwoCOneTWeakTimingTwoFiftyTwoPHolm$\\
Timing-winner mean & Weak signal & 756 & $\StageTwoCOneTWeakTimingSevenFiftySixMean$ & $[\StageTwoCOneTWeakTimingSevenFiftySixLo,\StageTwoCOneTWeakTimingSevenFiftySixHi]$ & $\StageTwoCOneTWeakTimingSevenFiftySixPHolm$\\
\bottomrule\end{tabular}
\end{table}

\subsection{Evidence-Guided Rule Proposals}\label{app:edits}
The genetic-programming loop in the main study proposes edits mechanically. A separate experiment asks whether a language model can use observed edit outcomes to propose more useful modifications. It uses \StageTwoBInstances{} fresh instances: \StageTwoBPerWorld{} with weak signal and \StageTwoBPerWorld{} without signal, both without premium. The recorded hosted model is \expandafter\nolinkurl\expandafter{\StageTwoBModel}. Three versions of its input provide the original numerical evidence, shuffled evidence, or evidence with numerical outcomes removed. A mechanical proposer provides a fourth comparison.

The proposers receive frozen evidence archives from four cycles of a reference search. Every executable proposal is matched with a random edit from the same operator family on the same parent. Both edits are scored, including cases in which the random edit coincides with the proposal. The measured effect is the proposal child's improvement over its parent minus the matched random child's improvement over that parent. Pair effects are averaged within each instance before inference; individual edits and search cycles are not independent samples.

Two parent sets distinguish reuse from transfer. \emph{Seen parents} appeared in the evidence archive; \emph{new parents} come from the program registry outside those evidence identifiers. Performance is measured on the seen calibration period and on held-out known-law continuations generated only after proposals and pairings are sealed. The held-out bank contains \StageTwoBCThreePaths{} paths with \StageTwoBCThreeLength{} scored days each, so its horizon differs from the main study's 252 days. For this extension, the held-out score is the median pathwise original relative-Sharpe score, rather than the main experiment's mean pathwise net Sharpe.

The three frozen tests use the weak-signal instances. On held-out data, full-evidence proposals improve over matched random edits by \StageTwoBOneMean{} $[\StageTwoBOneLo,\StageTwoBOneHi]$ on seen parents and \StageTwoBTwoMean{} $[\StageTwoBTwoLo,\StageTwoBTwoHi]$ on new parents. Neither comparison confirms a gain above the prespecified \StageTwoBOneNull{} Sharpe threshold. Full evidence minus the mechanical proposer is \StageTwoBThreeMean{} $[\StageTwoBThreeLo,\StageTwoBThreeHi]$ on seen parents; its two-sided test does not reject zero. These results leave the proposed benefit unresolved for this model and evidence channel. They do not establish equivalence between proposers. Table~\ref{tab:proposer-primary} gives the tests; Tables~\ref{tab:proposer-grid} and~\ref{tab:proposer-paired} retain all 32 descriptive cells and 24 paired differences.

We also asked whether an edit's visible historical benefit predicts its held-out benefit, using within-instance rank correlations. This was a descriptive audit from the outset, not a fourth confirmatory test. Its initial reader used a mismatched field name and could not align the visible effects. A corrected reader recovered all \StageTwoBFourCorrWeakTimingAligned{} weak-signal and \StageTwoBFourCorrIidNullAligned{} no-signal opportunities, with a defined correlation in every instance. Mean correlations are \StageTwoBFourCorrWeakTimingMean{} $[\StageTwoBFourCorrWeakTimingLo,\StageTwoBFourCorrWeakTimingHi]$ and \StageTwoBFourCorrIidNullMean{} $[\StageTwoBFourCorrIidNullLo,\StageTwoBFourCorrIidNullHi]$, respectively. Both intervals include zero (Table~\ref{tab:proposer-readout}). The correction changes the availability of the readout, not the outcomes of the three frozen tests.

\begin{table}[htbp]\centering
\small
\setlength{\tabcolsep}{4pt}
\renewcommand{\arraystretch}{1.18}
\caption{The three frozen proposer comparisons: weak-signal environment, 15 instances, held-out continuations. B1/B2 test a gain above 0.05; B3 tests a nonzero difference. No null is rejected after Holm adjustment.}\label{tab:proposer-primary}
\begin{tabular}{@{}l p{.36\linewidth}c r l r@{}}\toprule
ID & Comparison & Target & Estimate & 95\% interval & Holm $p$\\\midrule
B1 & Full evidence vs random; seen parents & $>0.05$ & $\StageTwoBOneMean$ & $[\StageTwoBOneLo,\StageTwoBOneHi]$ & $\StageTwoBOnePHolm$\\
B2 & Full evidence vs random; new parents & $>0.05$ & $\StageTwoBTwoMean$ & $[\StageTwoBTwoLo,\StageTwoBTwoHi]$ & $\StageTwoBTwoPHolm$\\
B3 & Full evidence vs mechanical; seen parents & $\ne0$ & $\StageTwoBThreeMean$ & $[\StageTwoBThreeLo,\StageTwoBThreeHi]$ & $\StageTwoBThreePHolm$\\
\bottomrule\end{tabular}
\end{table}
\begin{table}[htbp]\centering
\small
\setlength{\tabcolsep}{4pt}
\renewcommand{\arraystretch}{1.18}
\caption{Corrected descriptive evidence-transfer readout (B4). Each number is an across-instance mean of within-instance Spearman correlations. The original reader defined no instance-level correlations because it could not read the visible-effect field; the correction restores the data alignment. This audit is not a confirmatory member.}\label{tab:proposer-readout}
\begin{tabular}{@{}p{.19\linewidth}c r r l@{}}\toprule
Environment & Defined/planned & Aligned opportunities & Mean correlation & 95\% interval\\\midrule
Weak signal & \StageTwoBFourCorrWeakTimingNDefined/\StageTwoBFourCorrWeakTimingNInstances & \StageTwoBFourCorrWeakTimingAligned & $\StageTwoBFourCorrWeakTimingMean$ & $[\StageTwoBFourCorrWeakTimingLo,\StageTwoBFourCorrWeakTimingHi]$\\
No signal & \StageTwoBFourCorrIidNullNDefined/\StageTwoBFourCorrIidNullNInstances & \StageTwoBFourCorrIidNullAligned & $\StageTwoBFourCorrIidNullMean$ & $[\StageTwoBFourCorrIidNullLo,\StageTwoBFourCorrIidNullHi]$\\
\bottomrule\end{tabular}
\end{table}
The grids below report all proposer comparisons. Seen and new refer to the parent strategies. Calibration and held-out refer to the evaluation data. Each estimate uses 15 independent instances in its environment. The intervals are descriptive and unadjusted.

\begin{table}[htbp]\centering
\small
\setlength{\tabcolsep}{4pt}
\renewcommand{\arraystretch}{1.18}
\caption{All 32 proposer-versus-random cells. Each cell shows the paired mean and its saved 95\% interval; both environments have no premium.}\label{tab:proposer-grid}
\begin{tabular}{@{}p{.13\linewidth}p{.22\linewidth}p{.08\linewidth}p{.25\linewidth}p{.25\linewidth}@{}}\toprule
Environment & Proposer / contrast & Parent & Calibration & Held-out paths\\\midrule
No signal & Full evidence & Seen & \shortstack{$\StageTwoBGridIidNullFullSameCOneMean$\\$[\StageTwoBGridIidNullFullSameCOneLo,\StageTwoBGridIidNullFullSameCOneHi]$}\rule[-3pt]{0pt}{26pt} & \shortstack{$\StageTwoBGridIidNullFullSameCThreeMean$\\$[\StageTwoBGridIidNullFullSameCThreeLo,\StageTwoBGridIidNullFullSameCThreeHi]$}\rule[-3pt]{0pt}{26pt}\\
No signal & Full evidence & New & \shortstack{$\StageTwoBGridIidNullFullNewCOneMean$\\$[\StageTwoBGridIidNullFullNewCOneLo,\StageTwoBGridIidNullFullNewCOneHi]$}\rule[-3pt]{0pt}{26pt} & \shortstack{$\StageTwoBGridIidNullFullNewCThreeMean$\\$[\StageTwoBGridIidNullFullNewCThreeLo,\StageTwoBGridIidNullFullNewCThreeHi]$}\rule[-3pt]{0pt}{26pt}\\
No signal & Mechanical & Seen & \shortstack{$\StageTwoBGridIidNullMechanicalSameCOneMean$\\$[\StageTwoBGridIidNullMechanicalSameCOneLo,\StageTwoBGridIidNullMechanicalSameCOneHi]$}\rule[-3pt]{0pt}{26pt} & \shortstack{$\StageTwoBGridIidNullMechanicalSameCThreeMean$\\$[\StageTwoBGridIidNullMechanicalSameCThreeLo,\StageTwoBGridIidNullMechanicalSameCThreeHi]$}\rule[-3pt]{0pt}{26pt}\\
No signal & Mechanical & New & \shortstack{$\StageTwoBGridIidNullMechanicalNewCOneMean$\\$[\StageTwoBGridIidNullMechanicalNewCOneLo,\StageTwoBGridIidNullMechanicalNewCOneHi]$}\rule[-3pt]{0pt}{26pt} & \shortstack{$\StageTwoBGridIidNullMechanicalNewCThreeMean$\\$[\StageTwoBGridIidNullMechanicalNewCThreeLo,\StageTwoBGridIidNullMechanicalNewCThreeHi]$}\rule[-3pt]{0pt}{26pt}\\
No signal & Shuffled evidence & Seen & \shortstack{$\StageTwoBGridIidNullShuffledSameCOneMean$\\$[\StageTwoBGridIidNullShuffledSameCOneLo,\StageTwoBGridIidNullShuffledSameCOneHi]$}\rule[-3pt]{0pt}{26pt} & \shortstack{$\StageTwoBGridIidNullShuffledSameCThreeMean$\\$[\StageTwoBGridIidNullShuffledSameCThreeLo,\StageTwoBGridIidNullShuffledSameCThreeHi]$}\rule[-3pt]{0pt}{26pt}\\
No signal & Shuffled evidence & New & \shortstack{$\StageTwoBGridIidNullShuffledNewCOneMean$\\$[\StageTwoBGridIidNullShuffledNewCOneLo,\StageTwoBGridIidNullShuffledNewCOneHi]$}\rule[-3pt]{0pt}{26pt} & \shortstack{$\StageTwoBGridIidNullShuffledNewCThreeMean$\\$[\StageTwoBGridIidNullShuffledNewCThreeLo,\StageTwoBGridIidNullShuffledNewCThreeHi]$}\rule[-3pt]{0pt}{26pt}\\
No signal & Numberless evidence & Seen & \shortstack{$\StageTwoBGridIidNullNoNumbersSameCOneMean$\\$[\StageTwoBGridIidNullNoNumbersSameCOneLo,\StageTwoBGridIidNullNoNumbersSameCOneHi]$}\rule[-3pt]{0pt}{26pt} & \shortstack{$\StageTwoBGridIidNullNoNumbersSameCThreeMean$\\$[\StageTwoBGridIidNullNoNumbersSameCThreeLo,\StageTwoBGridIidNullNoNumbersSameCThreeHi]$}\rule[-3pt]{0pt}{26pt}\\
No signal & Numberless evidence & New & \shortstack{$\StageTwoBGridIidNullNoNumbersNewCOneMean$\\$[\StageTwoBGridIidNullNoNumbersNewCOneLo,\StageTwoBGridIidNullNoNumbersNewCOneHi]$}\rule[-3pt]{0pt}{26pt} & \shortstack{$\StageTwoBGridIidNullNoNumbersNewCThreeMean$\\$[\StageTwoBGridIidNullNoNumbersNewCThreeLo,\StageTwoBGridIidNullNoNumbersNewCThreeHi]$}\rule[-3pt]{0pt}{26pt}\\
Weak signal & Full evidence & Seen & \shortstack{$\StageTwoBGridWeakTimingFullSameCOneMean$\\$[\StageTwoBGridWeakTimingFullSameCOneLo,\StageTwoBGridWeakTimingFullSameCOneHi]$}\rule[-3pt]{0pt}{26pt} & \shortstack{$\StageTwoBGridWeakTimingFullSameCThreeMean$\\$[\StageTwoBGridWeakTimingFullSameCThreeLo,\StageTwoBGridWeakTimingFullSameCThreeHi]$}\rule[-3pt]{0pt}{26pt}\\
Weak signal & Full evidence & New & \shortstack{$\StageTwoBGridWeakTimingFullNewCOneMean$\\$[\StageTwoBGridWeakTimingFullNewCOneLo,\StageTwoBGridWeakTimingFullNewCOneHi]$}\rule[-3pt]{0pt}{26pt} & \shortstack{$\StageTwoBGridWeakTimingFullNewCThreeMean$\\$[\StageTwoBGridWeakTimingFullNewCThreeLo,\StageTwoBGridWeakTimingFullNewCThreeHi]$}\rule[-3pt]{0pt}{26pt}\\
Weak signal & Mechanical & Seen & \shortstack{$\StageTwoBGridWeakTimingMechanicalSameCOneMean$\\$[\StageTwoBGridWeakTimingMechanicalSameCOneLo,\StageTwoBGridWeakTimingMechanicalSameCOneHi]$}\rule[-3pt]{0pt}{26pt} & \shortstack{$\StageTwoBGridWeakTimingMechanicalSameCThreeMean$\\$[\StageTwoBGridWeakTimingMechanicalSameCThreeLo,\StageTwoBGridWeakTimingMechanicalSameCThreeHi]$}\rule[-3pt]{0pt}{26pt}\\
Weak signal & Mechanical & New & \shortstack{$\StageTwoBGridWeakTimingMechanicalNewCOneMean$\\$[\StageTwoBGridWeakTimingMechanicalNewCOneLo,\StageTwoBGridWeakTimingMechanicalNewCOneHi]$}\rule[-3pt]{0pt}{26pt} & \shortstack{$\StageTwoBGridWeakTimingMechanicalNewCThreeMean$\\$[\StageTwoBGridWeakTimingMechanicalNewCThreeLo,\StageTwoBGridWeakTimingMechanicalNewCThreeHi]$}\rule[-3pt]{0pt}{26pt}\\
Weak signal & Shuffled evidence & Seen & \shortstack{$\StageTwoBGridWeakTimingShuffledSameCOneMean$\\$[\StageTwoBGridWeakTimingShuffledSameCOneLo,\StageTwoBGridWeakTimingShuffledSameCOneHi]$}\rule[-3pt]{0pt}{26pt} & \shortstack{$\StageTwoBGridWeakTimingShuffledSameCThreeMean$\\$[\StageTwoBGridWeakTimingShuffledSameCThreeLo,\StageTwoBGridWeakTimingShuffledSameCThreeHi]$}\rule[-3pt]{0pt}{26pt}\\
Weak signal & Shuffled evidence & New & \shortstack{$\StageTwoBGridWeakTimingShuffledNewCOneMean$\\$[\StageTwoBGridWeakTimingShuffledNewCOneLo,\StageTwoBGridWeakTimingShuffledNewCOneHi]$}\rule[-3pt]{0pt}{26pt} & \shortstack{$\StageTwoBGridWeakTimingShuffledNewCThreeMean$\\$[\StageTwoBGridWeakTimingShuffledNewCThreeLo,\StageTwoBGridWeakTimingShuffledNewCThreeHi]$}\rule[-3pt]{0pt}{26pt}\\
Weak signal & Numberless evidence & Seen & \shortstack{$\StageTwoBGridWeakTimingNoNumbersSameCOneMean$\\$[\StageTwoBGridWeakTimingNoNumbersSameCOneLo,\StageTwoBGridWeakTimingNoNumbersSameCOneHi]$}\rule[-3pt]{0pt}{26pt} & \shortstack{$\StageTwoBGridWeakTimingNoNumbersSameCThreeMean$\\$[\StageTwoBGridWeakTimingNoNumbersSameCThreeLo,\StageTwoBGridWeakTimingNoNumbersSameCThreeHi]$}\rule[-3pt]{0pt}{26pt}\\
Weak signal & Numberless evidence & New & \shortstack{$\StageTwoBGridWeakTimingNoNumbersNewCOneMean$\\$[\StageTwoBGridWeakTimingNoNumbersNewCOneLo,\StageTwoBGridWeakTimingNoNumbersNewCOneHi]$}\rule[-3pt]{0pt}{26pt} & \shortstack{$\StageTwoBGridWeakTimingNoNumbersNewCThreeMean$\\$[\StageTwoBGridWeakTimingNoNumbersNewCThreeLo,\StageTwoBGridWeakTimingNoNumbersNewCThreeHi]$}\rule[-3pt]{0pt}{26pt}\\
\bottomrule\end{tabular}
\end{table}
\begin{table}[htbp]\centering
\small
\setlength{\tabcolsep}{4pt}
\renewcommand{\arraystretch}{1.18}
\caption{All 24 between-proposer paired differences. These compare the proposer-versus-random effects in Table~\ref{tab:proposer-grid}; each cell gives the mean and saved 95\% interval.}\label{tab:proposer-paired}
\begin{tabular}{@{}p{.13\linewidth}p{.22\linewidth}p{.08\linewidth}p{.25\linewidth}p{.25\linewidth}@{}}\toprule
Environment & Proposer / contrast & Parent & Calibration & Held-out paths\\\midrule
No signal & Full $-$ shuffled & Seen & \shortstack{$\StageTwoBGridIidNullFullMinusShuffledSameCOneMean$\\$[\StageTwoBGridIidNullFullMinusShuffledSameCOneLo,\StageTwoBGridIidNullFullMinusShuffledSameCOneHi]$}\rule[-3pt]{0pt}{26pt} & \shortstack{$\StageTwoBGridIidNullFullMinusShuffledSameCThreeMean$\\$[\StageTwoBGridIidNullFullMinusShuffledSameCThreeLo,\StageTwoBGridIidNullFullMinusShuffledSameCThreeHi]$}\rule[-3pt]{0pt}{26pt}\\
No signal & Full $-$ shuffled & New & \shortstack{$\StageTwoBGridIidNullFullMinusShuffledNewCOneMean$\\$[\StageTwoBGridIidNullFullMinusShuffledNewCOneLo,\StageTwoBGridIidNullFullMinusShuffledNewCOneHi]$}\rule[-3pt]{0pt}{26pt} & \shortstack{$\StageTwoBGridIidNullFullMinusShuffledNewCThreeMean$\\$[\StageTwoBGridIidNullFullMinusShuffledNewCThreeLo,\StageTwoBGridIidNullFullMinusShuffledNewCThreeHi]$}\rule[-3pt]{0pt}{26pt}\\
No signal & Full $-$ numberless & Seen & \shortstack{$\StageTwoBGridIidNullFullMinusNoNumbersSameCOneMean$\\$[\StageTwoBGridIidNullFullMinusNoNumbersSameCOneLo,\StageTwoBGridIidNullFullMinusNoNumbersSameCOneHi]$}\rule[-3pt]{0pt}{26pt} & \shortstack{$\StageTwoBGridIidNullFullMinusNoNumbersSameCThreeMean$\\$[\StageTwoBGridIidNullFullMinusNoNumbersSameCThreeLo,\StageTwoBGridIidNullFullMinusNoNumbersSameCThreeHi]$}\rule[-3pt]{0pt}{26pt}\\
No signal & Full $-$ numberless & New & \shortstack{$\StageTwoBGridIidNullFullMinusNoNumbersNewCOneMean$\\$[\StageTwoBGridIidNullFullMinusNoNumbersNewCOneLo,\StageTwoBGridIidNullFullMinusNoNumbersNewCOneHi]$}\rule[-3pt]{0pt}{26pt} & \shortstack{$\StageTwoBGridIidNullFullMinusNoNumbersNewCThreeMean$\\$[\StageTwoBGridIidNullFullMinusNoNumbersNewCThreeLo,\StageTwoBGridIidNullFullMinusNoNumbersNewCThreeHi]$}\rule[-3pt]{0pt}{26pt}\\
No signal & Full $-$ mechanical & Seen & \shortstack{$\StageTwoBGridIidNullFullMinusMechanicalSameCOneMean$\\$[\StageTwoBGridIidNullFullMinusMechanicalSameCOneLo,\StageTwoBGridIidNullFullMinusMechanicalSameCOneHi]$}\rule[-3pt]{0pt}{26pt} & \shortstack{$\StageTwoBGridIidNullFullMinusMechanicalSameCThreeMean$\\$[\StageTwoBGridIidNullFullMinusMechanicalSameCThreeLo,\StageTwoBGridIidNullFullMinusMechanicalSameCThreeHi]$}\rule[-3pt]{0pt}{26pt}\\
No signal & Full $-$ mechanical & New & \shortstack{$\StageTwoBGridIidNullFullMinusMechanicalNewCOneMean$\\$[\StageTwoBGridIidNullFullMinusMechanicalNewCOneLo,\StageTwoBGridIidNullFullMinusMechanicalNewCOneHi]$}\rule[-3pt]{0pt}{26pt} & \shortstack{$\StageTwoBGridIidNullFullMinusMechanicalNewCThreeMean$\\$[\StageTwoBGridIidNullFullMinusMechanicalNewCThreeLo,\StageTwoBGridIidNullFullMinusMechanicalNewCThreeHi]$}\rule[-3pt]{0pt}{26pt}\\
Weak signal & Full $-$ shuffled & Seen & \shortstack{$\StageTwoBGridWeakTimingFullMinusShuffledSameCOneMean$\\$[\StageTwoBGridWeakTimingFullMinusShuffledSameCOneLo,\StageTwoBGridWeakTimingFullMinusShuffledSameCOneHi]$}\rule[-3pt]{0pt}{26pt} & \shortstack{$\StageTwoBGridWeakTimingFullMinusShuffledSameCThreeMean$\\$[\StageTwoBGridWeakTimingFullMinusShuffledSameCThreeLo,\StageTwoBGridWeakTimingFullMinusShuffledSameCThreeHi]$}\rule[-3pt]{0pt}{26pt}\\
Weak signal & Full $-$ shuffled & New & \shortstack{$\StageTwoBGridWeakTimingFullMinusShuffledNewCOneMean$\\$[\StageTwoBGridWeakTimingFullMinusShuffledNewCOneLo,\StageTwoBGridWeakTimingFullMinusShuffledNewCOneHi]$}\rule[-3pt]{0pt}{26pt} & \shortstack{$\StageTwoBGridWeakTimingFullMinusShuffledNewCThreeMean$\\$[\StageTwoBGridWeakTimingFullMinusShuffledNewCThreeLo,\StageTwoBGridWeakTimingFullMinusShuffledNewCThreeHi]$}\rule[-3pt]{0pt}{26pt}\\
Weak signal & Full $-$ numberless & Seen & \shortstack{$\StageTwoBGridWeakTimingFullMinusNoNumbersSameCOneMean$\\$[\StageTwoBGridWeakTimingFullMinusNoNumbersSameCOneLo,\StageTwoBGridWeakTimingFullMinusNoNumbersSameCOneHi]$}\rule[-3pt]{0pt}{26pt} & \shortstack{$\StageTwoBGridWeakTimingFullMinusNoNumbersSameCThreeMean$\\$[\StageTwoBGridWeakTimingFullMinusNoNumbersSameCThreeLo,\StageTwoBGridWeakTimingFullMinusNoNumbersSameCThreeHi]$}\rule[-3pt]{0pt}{26pt}\\
Weak signal & Full $-$ numberless & New & \shortstack{$\StageTwoBGridWeakTimingFullMinusNoNumbersNewCOneMean$\\$[\StageTwoBGridWeakTimingFullMinusNoNumbersNewCOneLo,\StageTwoBGridWeakTimingFullMinusNoNumbersNewCOneHi]$}\rule[-3pt]{0pt}{26pt} & \shortstack{$\StageTwoBGridWeakTimingFullMinusNoNumbersNewCThreeMean$\\$[\StageTwoBGridWeakTimingFullMinusNoNumbersNewCThreeLo,\StageTwoBGridWeakTimingFullMinusNoNumbersNewCThreeHi]$}\rule[-3pt]{0pt}{26pt}\\
Weak signal & Full $-$ mechanical & Seen & \shortstack{$\StageTwoBGridWeakTimingFullMinusMechanicalSameCOneMean$\\$[\StageTwoBGridWeakTimingFullMinusMechanicalSameCOneLo,\StageTwoBGridWeakTimingFullMinusMechanicalSameCOneHi]$}\rule[-3pt]{0pt}{26pt} & \shortstack{$\StageTwoBGridWeakTimingFullMinusMechanicalSameCThreeMean$\\$[\StageTwoBGridWeakTimingFullMinusMechanicalSameCThreeLo,\StageTwoBGridWeakTimingFullMinusMechanicalSameCThreeHi]$}\rule[-3pt]{0pt}{26pt}\\
Weak signal & Full $-$ mechanical & New & \shortstack{$\StageTwoBGridWeakTimingFullMinusMechanicalNewCOneMean$\\$[\StageTwoBGridWeakTimingFullMinusMechanicalNewCOneLo,\StageTwoBGridWeakTimingFullMinusMechanicalNewCOneHi]$}\rule[-3pt]{0pt}{26pt} & \shortstack{$\StageTwoBGridWeakTimingFullMinusMechanicalNewCThreeMean$\\$[\StageTwoBGridWeakTimingFullMinusMechanicalNewCThreeLo,\StageTwoBGridWeakTimingFullMinusMechanicalNewCThreeHi]$}\rule[-3pt]{0pt}{26pt}\\
\bottomrule\end{tabular}
\end{table}
\FloatBarrier

\subsection{Other Market Laws}
The four laws use the signed source implementation archived with C2. Innovations $\varepsilon_t$ and $\eta_t$ below are independent standard normal draws. In the volatility-null law, $v_t=0.96v_{t-1}+0.04(-4)+0.1\eta_t$, initial $v=-4$, and $x_t=[0.004+0.04/(1+e^{-v_t-4})]\tanh(\varepsilon_t)$. In the other three laws, $x_t=0.03\tanh(d_t\theta x_{t-2}/0.03+0.65\varepsilon_t)$, with one $\theta\sim U(0.5,0.8)$ per instance. Reversal fixes $d_t=-1$; nonlinear dependence sets $d_t=+1$ when $|x_{t-1}|<0.012$ and $-1$ otherwise; structural break switches $d_t$ from $+1$ to $-1$ on the first evaluation day. No premium is added. These parameters differ from the main weak-signal law, so this is an environment extension rather than a controlled change of signal alone. Evaluation paths continue the full recursion state at validation end, including volatility state and regime clock; they are not fresh pre-break reference draws.

\begin{table}[htbp]\centering
\small
\setlength{\tabcolsep}{4pt}
\renewcommand{\arraystretch}{1.18}
\caption{Mean primary contrast under the four additional laws (C2). All planned instances ran. Missing contrasts arise from invalid scores in a required cell; they are not treated as zeros. These are descriptive 95\% $t$ intervals, not four confirmatory tests.}\label{tab:other-laws}
\begin{tabular}{@{}p{.28\linewidth}c r r l@{}}\toprule
Market law & Valid/planned & Missing & Mean $D$ & 95\% interval\\\midrule
Volatility-null & \StageTwoCTwoVolNullNValid/32 & \StageTwoCTwoVolNullNNa & $\StageTwoCTwoVolNullMeanD$ & $[\StageTwoCTwoVolNullLo,\StageTwoCTwoVolNullHi]$\\
Reversal & \StageTwoCTwoReversalNValid/32 & \StageTwoCTwoReversalNNa & $\StageTwoCTwoReversalMeanD$ & $[\StageTwoCTwoReversalLo,\StageTwoCTwoReversalHi]$\\
Nonlinear & \StageTwoCTwoNonlinearNValid/32 & \StageTwoCTwoNonlinearNNa & $\StageTwoCTwoNonlinearMeanD$ & $[\StageTwoCTwoNonlinearLo,\StageTwoCTwoNonlinearHi]$\\
Structural break & \StageTwoCTwoBreakNValid/32 & \StageTwoCTwoBreakNNa & $\StageTwoCTwoBreakMeanD$ & $[\StageTwoCTwoBreakLo,\StageTwoCTwoBreakHi]$\\
\bottomrule\end{tabular}
\end{table}

\subsection{Neural-Generator Coverage and Descriptive Outcomes}
A1 compares the original-score exposure response between the original and sign-ablated GRU banks, testing equivalence within $\pm0.1$. A2 asks whether the timing-score winner's mean absolute exposure response on the sign-ablated bank is below 0.1. A3 asks whether both original- and timing-score winners have a mean timing component within $\pm0.1$ at zero shift on the sign-ablated bank. Each frozen statement requires complete coverage in its planned environment.

\begin{table}[htbp]\centering
\small
\setlength{\tabcolsep}{4pt}
\renewcommand{\arraystretch}{1.18}
\caption{Availability of the five neural-generator statements (A). All five are not estimable under the frozen complete-world rule. The first four rows have invalid required outcomes; the last lacks 48 unrun instances. Missing counts can overlap across statements.}\label{tab:neural-coverage}
\begin{tabular}{@{}l p{.29\linewidth}p{.29\linewidth}c r@{}}\toprule
ID & Quantity & Environment & Valid/planned & Missing\\\midrule
A1 & Exposure-response difference & No signal, no premium & \StageTwoAAOneIidNullNEstimable/\StageTwoAAOneIidNullNPlanned & \StageTwoAAOneIidNullNMissing\\
A1 & Exposure-response difference & No signal, premium & \StageTwoAAOneIidPremiumNEstimable/\StageTwoAAOneIidPremiumNPlanned & \StageTwoAAOneIidPremiumNMissing\\
A2 & Timing-score exposure response & No signal, no premium & \StageTwoAATwoIidNullNEstimable/\StageTwoAATwoIidNullNPlanned & \StageTwoAATwoIidNullNMissing\\
A2 & Timing-score exposure response & No signal, premium & \StageTwoAATwoIidPremiumNEstimable/\StageTwoAATwoIidPremiumNPlanned & \StageTwoAATwoIidPremiumNMissing\\
A3 & Joint timing-component equivalence & Weak signal, no premium & \StageTwoAAThreeWeakTimingNEstimable/\StageTwoAAThreeWeakTimingNPlanned & \StageTwoAAThreeWeakTimingNMissing\\
\bottomrule\end{tabular}
\end{table}
\begin{table}[htbp]\centering
\small
\setlength{\tabcolsep}{4pt}
\renewcommand{\arraystretch}{1.18}
\caption{Saved descriptive zero-shift test-Sharpe differences: original GRU bank minus its sign-ablated counterpart (A4). Counts refer to available instances and intervals are 95\% $t$ intervals. These descriptions do not substitute for the five unavailable formal results.}\label{tab:neural-descriptive}
\begin{tabular}{@{}p{.37\linewidth}r r l@{}}\toprule
Environment & $n$ & Mean difference & 95\% interval\\\midrule
No signal, no premium & \StageTwoAAFourIidNullN & $\StageTwoAAFourIidNullMean$ & $[\StageTwoAAFourIidNullLo,\StageTwoAAFourIidNullHi]$\\
No signal, premium & \StageTwoAAFourIidPremiumN & $\StageTwoAAFourIidPremiumMean$ & $[\StageTwoAAFourIidPremiumLo,\StageTwoAAFourIidPremiumHi]$\\
Weak signal, no premium & \StageTwoAAFourWeakTimingN & $\StageTwoAAFourWeakTimingMean$ & $[\StageTwoAAFourWeakTimingLo,\StageTwoAAFourWeakTimingHi]$\\
\bottomrule\end{tabular}
\end{table}

%% file: sections/provenance.tex
\section{Analysis Records and Reproduction}\label{app:repro}

The experimental program used timestamped internal freezes of protocols and analysis code. These records establish the order in which decisions were made; they are not public preregistrations. Development pilot instances are excluded from the formal simulation counts.

The saved record distinguishes three analysis stages. First, the intervention and its primary/gated hypotheses were fixed before the formal run. Second, the mean-treatment audit added paired intervals and a materiality reading after the original and corrected-search world means had already been examined. Third, the retained-pool audit fixed its cross-scoring procedure before choosing the new cross-cell winners. Original and renewed-search outcomes were already known at that time. Cross-cell winners were sealed before their saved evaluation outcomes were joined. Thus the latter analyses remain post hoc even though their computation followed written rules.

After examining the paired results, we checked whether each renewed-search winner appeared in the original retained list. We compared the stored fingerprint of the winning program with all 64 fingerprints on that instance's original list. This additional check was descriptive and used the same saved selections.

Previously recorded replay checks reproduced the intervention analysis within $10^{-12}$ and the ETF primary interval within \StageThreeSelfCheckPrimaryStr. The correction audit reproduced saved own-bank winners; the designated weak-signal renewed-search improvement agrees with the earlier mean-treatment audit. These replay results check consistency of saved computations, not independent replication with new data.

The numerical results come from archived program executions and analysis records. The source files include the values used to typeset the tables and the figures used in the paper. Repeating the original fitting and search runs would also require the experiment code and input data.

\paragraph{Use of AI tools.}
OpenAI Codex and other language-model assistants helped critique the study design, implement and debug the experiments, check analyses, find literature, draft and revise the text, translate material and prepare figures from code. The language model evaluated as a strategy proposer in Section~\ref{sec:extended-evidence} served a separate experimental role.